\documentclass[a4paper,11pt,openright]{article} 
\usepackage[a4paper,textwidth=13cm,textheight=22cm]{geometry}
\usepackage[english]{babel} 
\usepackage[latin1]{inputenc} 
\usepackage{amsmath,ascii,newunicodechar,amssymb,amsthm,amsfonts,amscd,authblk,dsfont,color,cancel,diagbox,enumerate,epsfig,eucal,fancyhdr,latexsym,lmodern,mathrsfs,mathtools,multicol,multirow,musicography,phaistos,skull,simpler-wick,subcaption,tikz-cd,secdot}
\usepackage[normalem]{ulem} 
\usepackage[multiuser]{fixme}
\FXRegisterAuthor{nd}{annd}{Nico} 
\FXRegisterAuthor{cvdv}{ancvdv}{Chris} 
\usetikzlibrary{shapes,snakes} 

\usepackage[bookmarksnumbered,colorlinks,linkcolor=red,citecolor=green,urlcolor=blue]{hyperref}
\usepackage{xr-hyper}
\usepackage[all,cmtip]{xy}
\usetikzlibrary{matrix,calc}

\definecolor{NiColor}{RGB}{77,77,255}
\definecolor{NiColoRed}{RGB}{255,77,77}
\definecolor{NiCitation}{RGB}{0,181,26}
\definecolor{revcolor}{RGB}{0,90,255} 

\definecolor{notneeded}{RGB}{230,120,0} 
\definecolor{newresult}{RGB}{128,0,160} 

\newtheoremstyle{numfirst}{\bigskipamount}{\bigskipamount}{\itshape}{}{\bfseries}{.}{ }%
{\thmnumber{(#2)}\enspace\thmname{#1}\thmnote{ (#3)}}
\newtheoremstyle{numfirstdef}{\bigskipamount}{\bigskipamount}{\normalfont}{}{\bfseries}{.}{ }%
{\thmnumber{(#2)}\enspace\thmname{#1}\thmnote{ (#3)}}
\theoremstyle{numfirst}
\newtheorem{theorem}{Theorem}
\newtheorem{proposition}[theorem]{Proposition}
\newtheorem{lemma}[theorem]{Lemma}
\newtheorem{corollary}[theorem]{Corollary}

\theoremstyle{numfirstdef}
\newtheorem{definition}[theorem]{Definition}
\newtheorem{remark}[theorem]{Remark}
\newtheorem{example}[theorem]{Example}

\numberwithin{equation}{section}

\def\bearray{\begin{eqnarray}}
\def\earray{\end{eqnarray}}
\def\beq{\begin{equation}}
\def\eeq{\end{equation}}

\def\b0{{\bf 0}}

\newsymbol\bt 1202             

\newsymbol\rest 1316         

\def\b{\textnormal{b}}

\begin{document}

\vspace*{1cm}
\begin{center}
{\Large Observables at infinity and the asymptotic\\[2pt] relative commutant of the quasi-local algebra}

\vspace{0.5cm}
Carmine De Rosa\(^{1}\), C.~J.~F. van de Ven\(^{2}\)

\vspace{0.2cm}
\(^{1}\)Department of Mathematics\\ Friedrich-Alexander-Universit\"at Erlangen-N\"urnberg\\ Cauerstra\ss e 11, 91058 Erlangen, Germany\\[2pt]
\(^{2}\) Department of Mathematics\\ Radboud University\\ Heyendaalse weg 13, 6525 AJ Nijmegen, The Netherlands
\smallskip

{\it E-mail addresses}: {\tt \(^1\)\href{mailto:carmine.de.rosa@fau.de}{carmine.de.rosa@fau.de},\quad \(^2\)\href{mailto:chris.vandeven@ru.nl}{chris.vandeven@ru.nl}}
\end{center}

\begin{abstract}
\noindent
In \cite{Ven2026}, a canonical, representation-free construction of \emph{global observables}, also called \emph{observables at infinity}, was introduced for both quantum and classical statistical mechanics. The resulting $C^*$-algebra, denoted $[\mathcal{C}]^\infty$, is the relative
commutant of the quasi-local algebra (canonically embedded via local families) in the quotient of the full $C^*$-product of the local algebras by the ideal of families vanishing along the net of finite regions. It is a net-indexed analogue of the central sequence algebra $\mathcal A_\infty \cap \mathcal A'$. We prove that $[\mathcal{C}]^\infty$ is non-separable and, for quantum spin systems, that its center consists precisely of the classes of asymptotically scalar families. We further characterize primary states on the quasi-local algebra by a clustering property of their ultrafilter extensions with respect to global observables, and show that global observables exhaust the center of every GNS representation. In addition, we show that macroscopic averages generate a commutative $C^*$-subalgebra of $[\mathcal{C}]^\infty$. Finally, we discuss the commutative case and relate the construction to the tail $\sigma$-algebra familiar from classical statistical mechanics.
\end{abstract}

\clearpage
\setcounter{tocdepth}{2}
\tableofcontents
\clearpage

\section{Introduction}
In \cite{Ven2026} a canonical construction of global observables for quantum and classical
lattice systems was introduced. Such observables play an important role in statistical
mechanics, in particular in the description of thermodynamic equilibrium and phase transitions
of interacting lattice systems. In this context, \emph{global observables}, also called
\emph{observables at infinity} or \emph{macroscopic observables}, are observables that do not
depend on any finite region of the underlying lattice $\Gamma$ (or more generally, a countable subset of $\mathbb{R}^d$), that is,  they are intrinsically defined as those observables
that asymptotically commute with all local observables. A main example in physics is the magnetization, i.e.\ the spatial average $|\Lambda|^{-1}\sum_{x\in\Lambda}\sigma^z_x$ of the local spins in the limit $\Lambda\nearrow\Gamma$ \cite{Hepp,DRW}. From a measure-theoretic point of view, global observables are a $C^*$-algebraic analogue of the tail-measurable functions that play a central role  in classical
statistical mechanics \cite{Georgii}.

Traditionally, observables at infinity are described in a \emph{state-dependent} way. Given a
state $\omega$ on the quasi-local algebra, one considers its GNS representation $\pi_\omega$ and
defines the \emph{algebra at infinity} as the intersection of the von Neumann algebras generated by
$\pi_\omega$ on the observables outside finite regions \cite{Bratteli_Robinson_1981_I,Bratteli_Robinson_1981_II,LR}. Triviality of this algebra is commonly taken as the defining property of pure thermodynamic phases and is equivalent to the \emph{uniform clustering property} of $\omega$
\cite[Prop. 2.3]{LR}, see also \cite[Thm.~IV.1.4]{Simon1993} and
\cite[Thm.~8.23]{Landsman_2017}. For quantum spin systems, where the local algebras are full matrix algebras, the algebra at infinity coincides with the center of the GNS representation \cite[Prop. 2.2]{LR}, so that its triviality is moreover equivalent to $\omega$ being \emph{primary}. For uniformly hyperfinite
algebras (which include the quasi-local algebra of quantum spin systems), this characterization of factor states by a cluster property goes back to Powers \cite{Powers1967}.
In this approach, however, macroscopic
observables are not elements of a fixed algebra: they exist only as weak limits in a particular
representation, and their existence depends on the chosen state.

The construction of \cite{Ven2026} avoids this. Starting from the \emph{full $C^*$-product} $\prod_\Lambda\mathcal B_\Lambda$, where
$\mathcal B_\Lambda=\bigotimes_{x\in\Lambda}\mathcal B_x$ is the minimal tensor product of unital $C^*$-algebras $\mathcal B_x$ associated with the sites $x\in\Gamma$, and its quotient $[\mathcal B]_\sim$ by the ideal of
families whose norms tend to zero as $\Lambda\nearrow\Gamma$, one obtains both the \emph{quasi-local algebra} $[\mathcal B]^\infty$, via a canonical embedding, and the \emph{algebra of global observables} $[\mathcal C]^\infty$ as
$C^*$-subalgebras of the same ambient algebra $[\mathcal B]_\sim$ (see \S\ref{sec:full} for details and \cite[\S II.8.1]{Blackadar_2006} for full $C^*$-products). The latter is precisely the \emph{relative commutant} of the quasi-local algebra $[\mathcal B]^\infty$ in $[\mathcal B]_\sim$. Global
observables thereby become state-independent elements of a $C^*$-algebra, in the same spirit as the quasi-local observables.
\\\\
\noindent
From the operator-algebraic point of view, $[\mathcal{C}]^\infty$ belongs to the same
family as the \emph{central sequence algebras} which play a prominent role in the structure and classification theory of $C^*$- and von Neumann algebras
\cite{McDuff,Kirchberg,TomsWinter}. Recall that for a unital $C^*$-algebra
$\mathcal{A}$ one may consider $\mathcal{A}_\infty=\ell^\infty(\mathbb{N},\mathcal{A})/c_0(\mathbb{N},\mathcal{A})$, into
which $\mathcal{A}$ embeds as constant sequences, and the central sequence algebra
$\mathcal{A}_\infty\cap\mathcal{A}'$ (or its ultrapower version $\mathcal{A}_\omega\cap \mathcal{A}'$, where
$\omega$ is a free ultrafilter on $\mathbb{N}$; \textit{cf.}
Kirchberg's algebra $F(\mathcal{A})$). Our algebra $[\mathcal C]^\infty=([\mathcal B]^\infty)'\cap[\mathcal B]_\sim$ follows the same principle, a relative commutant in a quotient of a product by a null ideal, although the setting differs in a couple of ways.

First, in $\mathcal A_\infty$ every component of a sequence lies in the same algebra $\mathcal A$, whereas the components of our families lie in the growing local algebras
$\mathcal B_\Lambda=\bigotimes_{x\in\Lambda}\mathcal B_x$, which depend on $\Lambda$.

Second, the index set is the directed set $\mathcal F$ of finite regions of $\Gamma$, so the construction
involves neither a choice of exhaustion of $\Gamma$ nor of an ultrafilter, and is therefore canonical
(see (\ref{rmk: exhaustion})~Remark). On $\mathbb N$ the filter of tails is the Fr\'echet (cofinite) filter, so
vanishing along the tails and vanishing at infinity coincide, both giving $c_0(\mathbb N,\mathcal A)$. On $\mathcal F$,
however, the filter of tails is, for infinite $\Gamma$, strictly finer than the Fr\'echet filter,  and accordingly the ideal $\mathcal I$ of families vanishing
along the net $\Lambda\nearrow\Gamma$ strictly contains the $c_0$-sum
$\bigoplus_\Lambda\mathcal B_\Lambda$, i.e.\ the direct $C^*$-sum of families vanishing at infinity, which is the analogue
of $c_0(\mathbb N,\mathcal A)$ in this setting.

Finally, since the components vary there is no diagonal embedding. Instead, the quasi-local algebra is embedded via local families, and this gives a
well-defined copy of it only modulo $\mathcal I$, not modulo
$\bigoplus_\Lambda\mathcal B_\Lambda$ (see (\ref{rmk 1})~Remark, (\ref{prop:quasi-local in quotient})~Proposition).

Despite these differences, the two constructions are related: restricting families to an exhaustion
$\Lambda_1\subseteq\Lambda_2\subseteq\cdots$ of $\Gamma$ by finite sets, i.e. sending
$[a_\Lambda]_\Lambda$ to the class of the sequence $(a_{\Lambda_n})_n$, each
$a_{\Lambda_n}\in\mathcal B_{\Lambda_n}$ being regarded as an element of the quasi-local algebra, yields a $*$-homomorphism from $[\mathcal C]^\infty$
into the central sequence algebra $\mathcal A_\infty\cap\mathcal A'$, where now $\mathcal A:=\mathcal B^\infty$ is the quasi-local
algebra (a UHF algebra if $\mathcal B=M_\kappa(\mathbb C)$).
This map is well
defined because every finite $K\subseteq\Gamma$ is eventually contained in $\Lambda_n$, and it lands in $\mathcal A_\infty\cap \mathcal{A}'$, as it sends quasi-local observables to constant sequences. It depends on the exhaustion and is not injective.

Consequently, several properties of $[\mathcal{C}]^\infty$, e.g. non-\hspace{0pt}separability, non-\hspace{0pt}commutativity and the
role of $[\mathcal C]^\infty$ in detecting factor states, may be compared with the behaviour of central sequences. For example, for $\mathcal{B}=M_\kappa(\mathbb{C})$ the quasi-local algebra $\mathcal{A}:=\mathcal{B}^\infty$ is a UHF algebra, hence separable, unital and not of type I, so that its
central sequence algebra $\mathcal A_\infty \cap \mathcal{A}'$ is non-commutative,  as is its ultrapower
version $\mathcal A_\omega\cap\mathcal A'$ 
\cite{AndoKirchberg}, just as $[\mathcal C]^\infty$ is.
\\\\
\noindent
In this paper we develop this framework further and give a detailed
analysis of $[\mathcal C]^\infty$. The paper is structured in the following manner.

In Section \ref{sec:generals} we first fix the notion of convergence along
the net of finite regions $\Lambda\nearrow\Gamma$, which defines the
thermodynamic limit, and recall the full $C^*$-product of the local algebras
and its quotient $[\mathcal B]_\sim$. Within this quotient we realize both
the quasi-local algebra and the algebra of global observables, and recall
their main features, such as non-commutativity.

In Section \ref{sec:non-separability} we demonstrate that $[\mathcal C]^\infty$
is not separable (see (\ref{prop:non-separable})~Proposition) by an argument based
on an uncountable separated family.

Subsequently, in Section \ref{sec:states} we relate $[\mathcal C]^\infty$ to
the state-dependent notions above. We introduce a notion of clustering for states on $[\mathcal B]_\sim$, and
prove in (\ref{thm:primary-clustering})~Theorem that a state on the quasi-local
algebra of a quantum spin system is primary if and only if its limit extensions to $[\mathcal{B}]_\sim$, obtained along cofinal ultrafilters, are clustering in this sense (equivalently, one of them is). This can be seen as a
counterpart of Powers' theorem \cite{Powers1967}, in which the approximate decorrelation from observables localized far away is replaced by exact factorization with respect to global observables. As a byproduct, suitable
compressions of global observables to the GNS space exhaust the center of
the GNS representation of every such state, \textit{cf.}
(\ref{cor:center-realized})~Corollary.

In Section \ref{sec:subalgebras} we study commutative $C^*$-subalgebras of
$[\mathcal C]^\infty$. For quantum spin systems, we determine the center of
$[\mathcal C]^\infty$, which we show to consist precisely of the classes of
asymptotically scalar families and to be isomorphic to
$\ell^\infty(\mathcal F)/\mathcal I_{\mathbb{C}}$, where
$\mathcal I_{\mathbb{C}}$ denotes the bounded complex-valued functions on
$\mathcal F$ vanishing along the net $\Lambda\nearrow\Gamma$,
\textit{cf.}\ (\ref{thm:center-quotient})~Theorem. We furthermore study the
algebra generated by spatial averages of translated local observables, which
is commutative and contains, e.g., the magnetization density.

Finally, in Section \ref{sec:commutative} we consider the commutative case
and relate the construction to the \emph{tail $\sigma$-algebra} of classical
statistical mechanics. More precisely, by exploiting symplectic geometry, we demonstrate in
(\ref{proposition 12})~Proposition that each element of the classical algebra of global observables canonically determines a bounded tail-measurable
function on the configuration space, so that global observables are, in this sense,
observables at infinity in the measure-theoretic sense.

For the sake of completeness, we provide an appendix recalling some standard facts on measurability and tail measurability.

\paragraph{Acknowledgments.}
C.J.F. van de Ven is supported by a  Marie Sk\l odowska-Curie Actions (MSCA) Fellowship for postdoctoral research, under project number 101210672--MACROQC and acknowledges the support of the European Commission. C. De Rosa acknowledges the support of INdAM--GNFM (Istituto Nazionale di Alta Matematica ``F.~Severi'', Gruppo Nazionale per la Fisica Matematica).

\paragraph{Data availability statement.} Data sharing is not applicable to this article as no new data were created or analysed in this study.

\paragraph{Clarification regarding \cite{Ven2026}.}
Furthermore, we would like to point out to the reader the following inaccuracies in \cite{Ven2026}. In
Eqs. (3)--(4), the ideal
$$
\mathcal I:=\Big\{(a_\Lambda)_\Lambda \;\Big|\; \lim_{\Lambda\nearrow\Gamma}\|a_\Lambda\|_\Lambda=0\Big\}
$$
was referred to as the direct $C^*$-sum and identified with
$\{(a_\Lambda)_\Lambda:(\|a_\Lambda\|_\Lambda)_\Lambda\in C_0(\{\Lambda\Subset\Gamma\})\}$. For infinite $\Gamma$, however, this direct sum is strictly contained in $\mathcal I$. All constructions in that article, including the quotient
$[\mathcal D]^\infty$ in Section 4, are based on the ideal $\mathcal I$ defined by Eq. (4). 
This does not affect the results of \cite{Ven2026}.

\section{$C^*$-algebraic construction of global observables in quantum statistical mechanics}\label{sec:generals}
\subsection{Full $C^*$-product}\label{sec:full}
Let $\Gamma \subset \mathbb{R}^d$ be a countably infinite set and denote  by $\mathcal{F}$ the set of finite subsets of $\Gamma$. We also write $\Lambda\Subset\Gamma$ for $\Lambda\in\mathcal F$. Ordered by inclusion, $\mathcal{F}$ is a directed set, and we obtain a notion of convergence along the net of finite subsets of $\Gamma$ directed by inclusion. 

Let $X$ be a normed space and let $F \colon \mathcal{F} \to X$ be a function
(or operator-valued map) defined on finite subsets of $\Gamma$. For
$\alpha \in X$ we write\footnote{This notion of convergence should not be confused with convergence
in the sense of van Hove, nor with the strictly stronger notion of ``vanishing at infinity''.}
$$
  \lim_{\Lambda \nearrow \Gamma} F(\Lambda) = \alpha,
$$
if for every $\varepsilon > 0$ there exists $K_\varepsilon \in \mathcal{F}$
such that
$$
  \|F(\Lambda) - \alpha\| < \varepsilon
  \quad \text{for all } \Lambda \in \mathcal{F} \text{ with }
  \Lambda \supseteq K_\varepsilon .
$$
This is called \textbf{convergence along the net of finite subsets of $\Gamma$, directed by
inclusion}. From a physical point of view, the limit only concerns regions that eventually contain any prescribed finite part of the lattice, i.e.\ any region in which measurements can actually be performed, whereas regions that
keep missing part of the system, however large, are ignored. In this work we apply this to real-valued functions such as $\Lambda\mapsto\|a_\Lambda\|_\Lambda$, i.e.\ with $X=\mathbb R$.

To each $x \in \Gamma$ we associate a unital $C^*$-algebra $\mathcal{B}_x$. In view of applications to lattice systems, we assume that each $\mathcal B_x$ is  a copy of one fixed unital $C^*$-algebra $\mathcal{B}$, and the index $x$ only records the lattice position.  The (minimal) tensor product of $\otimes_{x\in\Lambda}\mathcal{B}_x$ is denoted by $\mathcal{B}_\Lambda$, it is again a $C^*$-algebra with norm $\|\cdot\|_\Lambda$.
We then consider the \textbf{full $C^*$-product}
\begin{align*}
\prod_{\Lambda\in\mathcal{F}}\mathcal{B}_\Lambda
:= \Big\{ (a_\Lambda)_{\Lambda\in\mathcal{F}} \;\Big|\;
   a_\Lambda \in \mathcal{B}_\Lambda,\ 
   \sup_{\Lambda\in\mathcal{F}} \|a_\Lambda\|_\Lambda < \infty \Big\},
\end{align*}
equipped with pointwise operations. As is well known
\cite[II.8.1.2]{Blackadar_2006}, $\prod_{\Lambda\in\mathcal{F}}\mathcal{B}_\Lambda$
is a $C^*$-algebra with respect to the sup norm
$\|(a_\Lambda)_\Lambda\|_\infty := \sup_{\Lambda\in\mathcal{F}}\|a_\Lambda\|_\Lambda$.
Moreover, the set
\begin{align*}
\mathcal{I}
:= \Big\{(a_\Lambda)_\Lambda \in \prod_{\Lambda\in\mathcal{F}}\mathcal{B}_\Lambda
\;\Big|\; \lim_{\Lambda\nearrow\Gamma}\|a_\Lambda\|_\Lambda = 0\Big\}
\end{align*}
is a closed two-sided $*$-ideal in $\prod_{\Lambda\in\mathcal{F}}\mathcal{B}_\Lambda$.
For $(a_\Lambda)_\Lambda, (b_\Lambda)_\Lambda \in \prod_{\Lambda\in\mathcal{F}}\mathcal{B}_\Lambda$
we define the equivalence relation
\begin{align*}
(a_\Lambda)_\Lambda \sim (b_\Lambda)_\Lambda
\quad \overset{\text{def}}{\Longleftrightarrow} \quad
(a_\Lambda - b_\Lambda)_\Lambda \in \mathcal{I}
\quad \Longleftrightarrow \quad
\lim_{\Lambda\nearrow\Gamma}\|a_\Lambda - b_\Lambda\|_\Lambda = 0,
\end{align*}
and we denote by $[a_\Lambda]_\Lambda$ the equivalence class of
$(a_\Lambda)_\Lambda$. The quotient
\begin{align*}
[\mathcal{B}]_\sim := \prod_{\Lambda\in\mathcal{F}}\mathcal{B}_\Lambda \Big/ \mathcal{I}
\end{align*}
is a $C^*$-algebra \cite{Blackadar_2006}, whose elements are precisely the classes
$[a_\Lambda]_\Lambda$, with canonical quotient map
$q \colon \prod_{\Lambda\in\mathcal{F}}\mathcal{B}_\Lambda \to [\mathcal{B}]_\sim$,
$q\big((a_\Lambda)_\Lambda\big) = [a_\Lambda]_\Lambda$. Its norm is given by
\begin{align}\label{Eq: norm of the quotient algebra}
\big\|[a_\Lambda]_\Lambda\big\|_{[\mathcal{B}]_\sim}
:= \inf_{j\in\mathcal I}\|a-j\|_\infty
= \inf_{K\in\mathcal{F}}\ \sup_{\substack{\Lambda\in\mathcal{F}\\ \Lambda\supseteq K}}\|a_\Lambda\|_\Lambda= \limsup_{\Lambda\nearrow\Gamma}\|a_\Lambda\|_\Lambda,
\end{align}
where $a:=(a_\Lambda)_\Lambda$,
the second and third equality follow from an easy computation.
In this way, passing to the quotient identifies families (or nets) that represent the same observable in the limit as $\Lambda\nearrow\Gamma$, so that only essentially distinct  observables are captured. Of course, $[\mathcal{B}]_\sim$  is very large, so that one typically focuses on suitable $C^*$-subalgebras, e.g. the quasi-local algebra introduced below.

\subsection{Quasi-local algebras}\label{sec:quasi local}
We first construct the quasi-local algebra abstractly, as the inductive limit of the local algebras $\mathcal B_\Lambda$, and subsequently realize it concretely inside the quotient
$[\mathcal B]_\sim$. To this end, we recall that an \textbf{inductive system of local algebras} is the family
$(\mathcal{B}_\Lambda)_{\Lambda\Subset\Gamma}$, indexed by the finite subsets of
$\Gamma$ directed by inclusion, together with the canonical embeddings
$$
\iota_{\Lambda_0,\Lambda}\colon\mathcal{B}_{\Lambda_0}\to\mathcal{B}_\Lambda,
\qquad
\iota_{\Lambda_0,\Lambda}(b):=b\otimes \mathbf{1}_{\Lambda\setminus\Lambda_0},
\qquad \Lambda_0\subseteq\Lambda\Subset\Gamma .
$$
These are injective, hence isometric unital $*$-homomorphisms and satisfy
$\iota_{\Lambda,\Lambda}=\mathrm{id}$ and
$\iota_{\Lambda_1,\Lambda_2}\circ\iota_{\Lambda_0,\Lambda_1}=\iota_{\Lambda_0,\Lambda_2}$
for $\Lambda_0\subset\Lambda_1\subset\Lambda_2$.

The \textbf{algebraic direct limit}, denoted  by $\dot{\mathcal{B}}^\infty$, is constructed as follows. On the disjoint union
$\bigsqcup_{\Lambda\Subset\Gamma}\mathcal{B}_\Lambda=\{(\Lambda,b):\Lambda\Subset\Gamma,\ b\in\mathcal B_\Lambda\}$
we set $(\Lambda_1,b_1)\sim_{\rm ind}(\Lambda_2,b_2)$ if and only if
$\iota_{\Lambda_1,\Lambda}(b_1)=\iota_{\Lambda_2,\Lambda}(b_2)$ for some, equivalently every,
$\Lambda\supseteq\Lambda_1\cup\Lambda_2$. The equivalence of the two conditions follows from the compatibility and injectivity of the embeddings, and it implies that $\sim_{\rm ind}$ is an equivalence relation. Let 
$$
\dot{\mathcal{B}}^\infty:=\bigsqcup_{\Lambda\Subset\Gamma}\mathcal{B}_\Lambda\Big/\!\sim_{\rm ind}\,,
\qquad
j_\Lambda\colon\mathcal{B}_\Lambda\to\dot{\mathcal{B}}^\infty,\quad j_\Lambda(b):=[(\Lambda,b)] .
$$
Since $j_{\Lambda'}\circ\iota_{\Lambda,\Lambda'}=j_\Lambda$ for $\Lambda\subseteq\Lambda'$, finitely many
elements of $\dot{\mathcal{B}}^\infty$ can always be written in the form $j_\Lambda(a),j_\Lambda(b),\dots$ with a
common $\Lambda\Subset\Gamma$, and we define (with $\lambda\in\mathbb{C})$
\begin{align}\label{norm inf}
&j_\Lambda(a)+\lambda j_\Lambda(b):=j_\Lambda(a+\lambda b),\qquad
j_\Lambda(a)\,j_\Lambda(b):=j_\Lambda(ab),\nonumber\\
&j_\Lambda(a)^*:=j_\Lambda(a^*),\qquad
\|j_\Lambda(a)\|:=\|a\|_\Lambda .
\end{align}
These definitions do not depend on the choice of $\Lambda$ and of the representatives, because the
embeddings $\iota_{\Lambda,\Lambda'}$ are compatible isometric $*$-homomorphisms. Hence
$\dot{\mathcal{B}}^\infty$ is a normed $*$-algebra satisfying the $C^*$-identity, also dubbed the
\textbf{$*$-algebra of local observables}. 

It follows from the construction that
$$
\dot{\mathcal{B}}^\infty=\bigcup_{\Lambda\Subset\Gamma}j_\Lambda(\mathcal{B}_\Lambda)
$$
is a directed union of $*$-subalgebras, 
each isometrically isomorphic to $\mathcal{B}_\Lambda$ via $j_\Lambda$. Identifying
$\mathcal{B}_\Lambda$ with $j_\Lambda(\mathcal{B}_\Lambda)$ justifies the usual notation
$\dot{\mathcal{B}}^\infty=\bigcup_{\Lambda}\mathcal{B}_\Lambda$, and we write $b$ instead of $j_\Lambda(b)$ when
no confusion can arise.

The \textbf{inductive limit}
$$
\mathcal{B}^\infty:=\varinjlim\big(\mathcal{B}_\Lambda,\iota_{\Lambda_0,\Lambda}\big)
:=\overline{\dot{\mathcal{B}}^\infty}^{\,\|\cdot\|}
$$
is the completion of $\dot{\mathcal{B}}^\infty$ under norm \eqref{norm inf}. It is a $C^*$-algebra, also dubbed the
\textbf{quasi-local algebra}. Its elements, the so-called quasi-local
observables, are used in the mathematical formulation of quantum statistical
mechanics and the thermodynamic limit; see e.g. \cite{Bratteli_Robinson_1981_I,Bratteli_Robinson_1981_II} for an extensive discussion.

\begin{remark}\label{rmk 1}
The algebra $\dot{\mathcal B}^\infty$ of local observables is not a subalgebra of the full
$C^*$-product $\prod_{\Delta\Subset\Gamma}\mathcal B_\Delta$ in the natural way, i.e.
via the assignment $j_{\Lambda_0}(b)\mapsto\iota_{\Lambda_0}(b)$, $b\in\mathcal B_{\Lambda_0}$, where
$\iota_{\Lambda_0}\colon\mathcal{B}_{\Lambda_0}\to\prod_{\Delta\Subset\Gamma}\mathcal{B}_\Delta$ is defined by
\begin{align}\label{embedding}
\iota_{\Lambda_0}(b)_\Delta:=
\begin{cases}
\iota_{\Lambda_0,\Delta}(b), & \Delta\supseteq\Lambda_0,\\
0, & \text{otherwise}.
\end{cases}
\end{align}
Each component of $\iota_{\Lambda_0}$ is a $*$-homomorphism and the maps $\iota_{\Lambda_0,\Delta}$ are
isometric, so $\iota_{\Lambda_0}(b)$ is a bounded family with
$\|\iota_{\Lambda_0}(b)\|_\infty=\|b\|_{\Lambda_0}$, and $\iota_{\Lambda_0}$ is an injective (isometric)
$*$-homomorphism. However, these embeddings are not compatible with the identifications in
$\dot{\mathcal B}^\infty$: for $\Lambda_0\subsetneq\Lambda$ and $0\neq b\in\mathcal B_{\Lambda_0}$,
one has $j_{\Lambda_0}(b)=j_\Lambda\bigl(\iota_{\Lambda_0,\Lambda}(b)\bigr)$, but at $\Delta=\Lambda_0$
$$
\iota_{\Lambda}\bigl(\iota_{\Lambda_0,\Lambda}(b)\bigr)_\Delta=0,\qquad \iota_{\Lambda_0}(b)_\Delta=b\neq0 .
$$
Thus the assignment $j_{\Lambda_0}(b)\mapsto\iota_{\Lambda_0}(b)$ is not well defined on
$\dot{\mathcal B}^\infty$: two representatives of the same element give different families. In particular,
$\dot{\mathcal B}^\infty$, and hence its completion $\mathcal B^\infty$, is not naturally contained in the full
$C^*$-product. Note, however, that these families differ only at those $\Delta$ with $\Delta\not\supseteq\Lambda$, so that their difference lies in $\mathcal I$.
\hfill$\diamond$
\end{remark}
\noindent
In view of the previous remark, $\dot{\mathcal B}^\infty$ cannot be realized inside the full $C^*$-product in the natural way. However, since the defect lies in $\mathcal I$, it disappears after passing to the quotient $[\mathcal B]_\sim$. To see this, we work with families of the form $\iota_{\Lambda_0}(b)$, defined in \eqref{embedding}, with $\Lambda_0\Subset\Gamma$ and $b\in\mathcal B_{\Lambda_0}$, which do belong to the full $C^*$-product, and pass to their classes in $[\mathcal B]_\sim$. A family of this form is called (strictly) \textbf{local}.
These give rise to a $C^*$-algebra as follows. Let
$$
\mathcal B_{\rm loc}\subset\prod_{\Lambda\Subset\Gamma}\mathcal B_\Lambda
$$
be the $*$-subalgebra generated by the local families.
Since
$\iota_{\Lambda_0}(a)\,\iota_{\Lambda_1}(b)=\iota_{\Lambda_0\cup\Lambda_1}(c)$ with
$c=(a\otimes\mathbf 1_{\Lambda_1\setminus\Lambda_0})(b\otimes\mathbf 1_{\Lambda_0\setminus\Lambda_1})\in\mathcal B_{\Lambda_0\cup\Lambda_1}$
and $\iota_{\Lambda_0}(a)^*=\iota_{\Lambda_0}(a^*)$, the linear span of the local families is already
a $*$-algebra, so $\mathcal B_{\rm loc}$ is the linear span of the local families. Define
$$
[\mathcal B]^\infty:=\overline{q(\mathcal B_{\rm loc})}^{\,\|\cdot\|}\subset[\mathcal B]_\sim ,
$$
the closure being taken in $[\mathcal B]_\sim$ with respect to the norm
\eqref{Eq: norm of the quotient algebra}. As the closure of a $*$-subalgebra of the $C^*$-algebra $[\mathcal B]_\sim$, $[\mathcal B]^\infty$ is a $C^*$-subalgebra of $[\mathcal B]_\sim$.

The following proposition shows that the defect indeed disappears in the quotient: $q(\mathcal B_{\rm loc})$ is a faithful copy of
$\dot{\mathcal B}^\infty$, and $[\mathcal B]^\infty$ a faithful copy of $\mathcal B^\infty$.

\begin{proposition}\label{prop:quasi-local in quotient}
The assignment
$$
\Phi\colon\dot{\mathcal{B}}^\infty\longrightarrow[\mathcal{B}]_{\sim},\qquad
\Phi\bigl(j_\Lambda(a)\bigr):=q\bigl(\iota_\Lambda(a)\bigr)\quad\text{for } a\in\mathcal B_\Lambda,\ \Lambda\Subset\Gamma ,
$$
yields a well-defined isometric $*$-homomorphism with $\Phi(\dot{\mathcal B}^\infty)=q(\mathcal B_{\rm loc})$.
Consequently, $\Phi$ extends uniquely to a $*$-isomorphism
$$
\overline{\Phi}\colon\mathcal{B}^\infty\longrightarrow[\mathcal{B}]^\infty
$$
of the quasi-local algebra onto $[\mathcal B]^\infty=\overline{q(\mathcal B_{\rm loc})}$.
\end{proposition}

\begin{proof}
We first show that $\Phi$ is well defined. Let $j_{\Lambda_1}(a_1)=j_{\Lambda_2}(a_2)$, i.e.\
$(\Lambda_1,a_1)\sim_{\rm ind}(\Lambda_2,a_2)$, and set $M:=\Lambda_1\cup\Lambda_2$. For every
$\Delta\supseteq M$, compatibility of the embeddings gives
$$
\iota_{\Lambda_1}(a_1)_\Delta
=\iota_{M,\Delta}\bigl(\iota_{\Lambda_1,M}(a_1)\bigr)
=\iota_{M,\Delta}\bigl(\iota_{\Lambda_2,M}(a_2)\bigr)
=\iota_{\Lambda_2}(a_2)_\Delta .
$$
Thus $\iota_{\Lambda_1}(a_1)-\iota_{\Lambda_2}(a_2)$ vanishes for all $\Delta\supseteq M$, hence
belongs to $\mathcal{I}$, and $q\bigl(\iota_{\Lambda_1}(a_1)\bigr)=q\bigl(\iota_{\Lambda_2}(a_2)\bigr)$.

Next, $\Phi$ is a $*$-homomorphism. Each $\iota_\Lambda\colon\mathcal{B}_\Lambda\to\prod_{\Delta\Subset\Gamma}\mathcal{B}_\Delta$
is a $*$-homomorphism, since the operations in the full $C^*$-product are componentwise and every
component of $\iota_\Lambda$ is either the $*$-homomorphism $\iota_{\Lambda,\Delta}$ or $0$. Given
$x,y\in\dot{\mathcal{B}}^\infty$, write $x=j_\Lambda(a)$ and $y=j_\Lambda(b)$ with a common $\Lambda$. By
\eqref{norm inf}, and since $q$ is a $*$-homomorphism,
$$
\Phi(xy)=\Phi\bigl(j_\Lambda(ab)\bigr)=q\bigl(\iota_\Lambda(a)\,\iota_\Lambda(b)\bigr)
=q\bigl(\iota_\Lambda(a)\bigr)\,q\bigl(\iota_\Lambda(b)\bigr)=\Phi(x)\,\Phi(y),
$$
and in the same way $\Phi$ is linear and $\Phi(x^*)=\Phi(x)^*$.

Moreover, if $a\in \mathcal{B}_{\Lambda_0}$, then
$\|\iota_{\Lambda_0}(a)_\Delta\|_\Delta=\|a\|_{\Lambda_0}$ for every $\Delta\supseteq\Lambda_0$, and
$\|\iota_{\Lambda_0}(a)_\Delta\|_\Delta=0$ otherwise. Hence, by \eqref{Eq: norm of the quotient algebra} and \eqref{norm inf},
$$
\bigl\|\Phi\bigl(j_{\Lambda_0}(a)\bigr)\bigr\|_{[\mathcal{B}]_{\sim}}=
\limsup_{\Delta\nearrow\Gamma}
\|\iota_{\Lambda_0}(a)_\Delta\|_\Delta=
\|a\|_{\Lambda_0}=\bigl\|j_{\Lambda_0}(a)\bigr\| .
$$
Thus $\Phi$ is isometric.

Its range is $q(\mathcal B_{\rm loc})$. Indeed,
$\Phi(\dot{\mathcal B}^\infty)=\bigcup_\Lambda q\bigl(\iota_\Lambda(\mathcal B_\Lambda)\bigr)\subseteq q(\mathcal B_{\rm loc})$, and
conversely, $\Phi(\dot{\mathcal B}^\infty)$ is a $*$-subalgebra of $[\mathcal B]_\sim$ containing the classes of all
local families, hence it contains $q(\mathcal B_{\rm loc})$, the $*$-algebra generated by these classes.
By density of $\dot{\mathcal{B}}^\infty\subset \mathcal{B}^\infty$ and completeness
of $[\mathcal{B}]_\sim$, $\Phi$ extends uniquely to an isometric
$*$-homomorphism
$$
\overline{\Phi}\colon\mathcal{B}^\infty
\longrightarrow[\mathcal{B}]_{\sim}.
$$

Being isometric, $\overline{\Phi}$ is injective. Its range $\overline{\Phi}(\mathcal{B}^\infty)$ is closed and contains $\Phi(\dot{\mathcal B}^\infty)=q(\mathcal B_{\rm loc})$, and thus
$[\mathcal{B}]^\infty=\overline{q(\mathcal B_{\rm loc})}\subseteq\overline{\Phi}(\mathcal{B}^\infty)$.
On the other hand, by continuity of $\overline{\Phi}$ and density of
$\dot{\mathcal{B}}^\infty$ in $\mathcal{B}^\infty$,
$\overline{\Phi}(\mathcal{B}^\infty)\subseteq\overline{q(\mathcal B_{\rm loc})}=[\mathcal{B}]^\infty$.
Hence $\overline\Phi$ is an isometric $*$-isomorphism of $\mathcal B^\infty$ onto $[\mathcal B]^\infty$.
\end{proof}

\noindent
Where convenient in this paper, we also abbreviate $\Phi(b):=\Phi(j_{\Lambda_0}(b))=q(\iota_{\Lambda_0}(b))\in[\mathcal B]^\infty$
for $b\in\mathcal B_{\Lambda_0}$.
\\\\
\noindent
Besides the quasi-local observables, the $C^*$-algebra $[\mathcal{B}]_\sim$ contains many other elements for which the natural expectation value $\lim_{\Lambda\nearrow\Gamma}\omega(a_\Lambda)$ fails to exist for certain physically relevant states $\omega$ on $\mathcal B^\infty$, such as certain translation-invariant states. Note that this limit, whenever it exists, depends only on the class $[a_\Lambda]_\Lambda$, since $|\omega(a_\Lambda)-\omega(b_\Lambda)|\le\|a_\Lambda-b_\Lambda\|_\Lambda$. For example, let $\mathcal B=M_2(\mathbb C)$ and consider the family $(a_\Lambda)_\Lambda$ with
$$
a_\Lambda := \bigotimes_{x \in \Lambda} \sigma^1_x,
$$
where $\sigma^1_x$ is the Pauli matrix $\sigma^1$ at site $x$.  For the product state $\omega=\bigotimes_x\rho$, with $\rho$ a state on $M_2(\mathbb C)$ such that $\rho(\sigma^1)=-1$, one has $\omega(a_\Lambda)=(-1)^{|\Lambda|}$, which has no limit along the net.

\subsection{Algebra of global observables}
We now construct another $C^*$-subalgebra of $\prod_{\Lambda\Subset\Gamma}\mathcal{B}_\Lambda$. Let
$$
\mathcal{C}^\infty:=\Big\{(a_\Lambda)_\Lambda\in\prod_{\Lambda\Subset\Gamma}\mathcal{B}_\Lambda\ :\
\lim_{\Lambda\nearrow\Gamma}\big\|[a_\Lambda,b_\Lambda]\big\|_\Lambda=0\ \text{ for all } b\in\mathcal B_{\rm loc}\Big\}.
$$
It is not difficult to see that $\mathcal{C}^\infty$ is a norm-closed $*$-subalgebra of
$\prod_{\Lambda\Subset\Gamma}\mathcal{B}_\Lambda$, and hence a $C^*$-algebra
\cite[Lemma 3]{Ven2026}. Moreover, $\mathcal{I}\subset\mathcal{C}^\infty$: indeed, for $a\in\mathcal{I}$ and
$b\in\mathcal{B}_{\rm loc}$ we have
$\|[a_\Lambda,b_\Lambda]\|_\Lambda\leq 2\|a_\Lambda\|_\Lambda\|b\|_\infty\to0$
as $\Lambda\nearrow\Gamma$. In particular, whether $a\in\mathcal C^\infty$ depends only on
the class $q(a)$. 
Motivated by the ideas described in \cite[Sec.~2.3.6]{Enter}, we introduce the following definition.
\begin{definition}
The $C^*$-algebra
$$
[\mathcal{C}]^\infty:=\mathcal{C}^\infty/\mathcal{I}=q(\mathcal{C}^\infty)\subset[\mathcal B]_\sim
$$
is called the \textbf{algebra of global observables}.
\hfill$\diamond$
\end{definition}
\noindent
For $a\in\prod_{\Lambda\Subset\Gamma}\mathcal{B}_\Lambda$ and $b\in\mathcal{B}_{\rm loc}$ we have
$[q(a),q(b)]=q\big([a,b]\big)$, which vanishes if and only if $[a,b]\in\mathcal{I}$, i.e.\ if and
only if $\lim_{\Lambda\nearrow\Gamma}\|[a_\Lambda,b_\Lambda]\|_\Lambda=0$. Thus $q(a)$ commutes with
$q(\mathcal B_{\rm loc})$ if and only if $a\in\mathcal C^\infty$, which is
equivalent to $q(a)\in[\mathcal C]^\infty$. 
Hence, 
$$
[\mathcal{C}]^\infty=q(\mathcal B_{\rm loc})'\cap[\mathcal{B}]_\sim=q(\mathcal B_{\rm loc})'
=\big([\mathcal B]^\infty\big)',
$$
where $'$ denotes the commutant in $[\mathcal B]_\sim$, and the third equality holds since $[\mathcal B]^\infty$ is the norm closure of
$q(\mathcal B_{\rm loc})$ and an element commuting with a set also commutes with its norm closure. In particular, $[\mathcal C]^\infty$ is
the relative commutant of the quasi-local algebra in $[\mathcal B]_\sim$, and a
$C^*$-subalgebra of $[\mathcal B]_\sim$.

Furthermore, for $\Lambda\Subset\Gamma$ we define
$$
\mathcal{C}_\Lambda^\infty:=\Big\{(a_{\Delta})_{\Delta}\in\prod_{\Delta\Subset\Gamma}\mathcal{B}_{\Delta}\ :\
\lim_{\Delta\nearrow\Gamma}\big\|[a_{\Delta},\iota_\Lambda(b)_{\Delta}]\big\|_{\Delta}=0
\ \text{ for all } b\in\mathcal{B}_\Lambda\Big\}.
$$

\noindent
The following holds true.
\begin{lemma}\label{lem:q-Cinfty-lambda-closed}
For every $\Lambda\Subset\Gamma$, the set $\mathcal{C}^\infty_\Lambda$ is a
$C^*$-subalgebra of $\prod_{\Delta\Subset\Gamma}\mathcal{B}_\Delta$ containing $\mathcal I$,
and $q(\mathcal{C}^\infty_\Lambda)=\mathcal{C}^\infty_\Lambda/\mathcal{I}$ is a $C^*$-subalgebra of
$[\mathcal{B}]_{\sim}$. Moreover, $\mathcal C^\infty=\bigcap_{\Lambda\Subset\Gamma}\mathcal C^\infty_\Lambda$.
\end{lemma}
\begin{proof}
Let $a\in\prod_{\Delta\Subset\Gamma}\mathcal{B}_\Delta$. For every $b\in\mathcal{B}_\Lambda$ we have
$[q(a),q(\iota_\Lambda(b))]=q\big([a,\iota_\Lambda(b)]\big)$, which vanishes if and only if
$[a,\iota_\Lambda(b)]\in\mathcal{I}$, i.e.\ if and only if
$\lim_{\Delta\nearrow\Gamma}\|[a_\Delta,\iota_\Lambda(b)_\Delta]\|_\Delta=0$. Hence, writing
$S_\Lambda:=q\big(\iota_\Lambda(\mathcal{B}_\Lambda)\big)'\cap[\mathcal{B}]_\sim$,
$$
\mathcal{C}^\infty_\Lambda=q^{-1}(S_\Lambda)
\qquad\text{and}\qquad
q(\mathcal{C}^\infty_\Lambda)=S_\Lambda,
$$
where the second identity uses that $q$ is surjective. Since
$q(\iota_\Lambda(\mathcal{B}_\Lambda))$ is self-adjoint, its relative commutant $S_\Lambda$ is a
$C^*$-subalgebra of $[\mathcal{B}]_\sim$. Its preimage under the $*$-homomorphism $q$ is
therefore a $C^*$-subalgebra of $\prod_{\Delta\Subset\Gamma}\mathcal{B}_\Delta$. In particular,
$\mathcal{I}=q^{-1}(0)\subset\mathcal{C}^\infty_\Lambda$, so that
$q(\mathcal{C}^\infty_\Lambda)=\mathcal{C}^\infty_\Lambda/\mathcal{I}$.

Finally, $\mathcal C^\infty\subseteq\mathcal C^\infty_\Lambda$ for every $\Lambda$, since
$\iota_\Lambda(\mathcal B_\Lambda)\subset\mathcal B_{\rm loc}$. 
Conversely, if $a\in\bigcap_\Lambda\mathcal C^\infty_\Lambda$, then $[a,\iota_\Lambda(b)]\in\mathcal I$
for all $\Lambda\Subset\Gamma$ and $b\in\mathcal B_\Lambda$, hence $[a,x]\in\mathcal I$ for all
$x\in\mathcal B_{\rm loc}$, since $\mathcal B_{\rm loc}$ is the linear span of the local families.
Thus $a\in\mathcal C^\infty$.
\end{proof}

\begin{remark}\label{rmk: exhaustion}
We would like to point out that the $C^*$-algebra $\mathcal{C}^\infty$ depends only on the net
of local $C^*$-algebras over the directed set of finite subsets of $\Gamma$, and not on any
particular exhaustion of $\Gamma$. Indeed, the elements $(a_\Lambda)_\Lambda$ of the full
$C^*$-product are indexed by \emph{all} finite subsets of $\Gamma$ simultaneously, the
$*$-algebra $\mathcal B_{\rm loc}$ is generated by the local families $\iota_{\Lambda_0}(b)$,
$\Lambda_0\Subset\Gamma$, $b\in\mathcal B_{\Lambda_0}$, which are defined without
reference to an exhaustion, and the defining condition
$$
(a_\Lambda)_\Lambda\in\mathcal{C}^\infty\iff
\lim_{\Lambda\nearrow\Gamma}\big\|[a_\Lambda,b_\Lambda]\big\|_\Lambda=0
\quad\text{for all } b\in\mathcal{B}_{\rm loc}
$$
involves only limits along this directed set. The same holds for the ideal $\mathcal I$,
and hence for $[\mathcal B]_\sim$ and $[\mathcal C]^\infty$.
\hfill$\diamond$
\end{remark}

\noindent
If $\mathcal B$ is non-commutative, the $C^*$-algebra $[\mathcal{C}]^\infty$ turns out to be non-commutative \cite[Lemma 6]{Ven2026}, see also (\ref{ex:ncc})~Example below.
\noindent
Typical elements are observables ``translated to infinity'', defined as follows.
Let $\Gamma=\mathbb{Z}^d$ and let $\gamma^x$, $x\in\mathbb{Z}^d$, denote the
translations.  For a local observable $b\in\mathcal{B}_{\Lambda_0}$, $\Lambda_0\Subset\Gamma$, choose for each
$\Lambda\Subset\Gamma$ a vector $x_\Lambda\in\mathbb{Z}^d$ with $\Lambda_0+x_\Lambda\subseteq\Lambda$,
whenever such a vector exists, in such a way that $|x_\Lambda|\to\infty$ as
$\Lambda\nearrow\Gamma$, and define the family
$$
b_\Lambda :=
\begin{cases}
\iota_{\Lambda_0+x_\Lambda,\Lambda}\big(\gamma^{x_\Lambda}(b)\big), & \text{if } \Lambda_0+x\subseteq\Lambda \text{ for some } x\in\mathbb Z^d,\\
0, & \text{otherwise}.
\end{cases}
$$
Then $(b_\Lambda)_\Lambda\in\mathcal{C}^\infty$.
Such observables play a role, e.g., in the study of correlations: these are
expectation values of products of local observables and their far-away
translates, and their asymptotic behaviour encodes the thermodynamic phase
structure of the system.  Besides the observables translated to infinity, we give another example of a
global observable.
\begin{example}\label{ex:ncc}
Let $\Gamma=\mathbb{N}$, and let $a$ be a single-site matrix with $\|a\|=1$ that is
not a multiple of $\mathbf{1}$. For $\Lambda=\{x_1<\dots<x_n\}\Subset\mathbb{N}$ let
$c_\Lambda\in\mathcal{B}_\Lambda$ be the tensor product with $\mathbf{1}$ at the
sites $x_1,\dots,x_{n-\lfloor n/2\rfloor}$ and $a$ at the sites
$x_{n-\lfloor n/2\rfloor+1},\dots,x_n$, i.e.\ $a$ on the upper half of $\Lambda$.
Then $c=(c_\Lambda)_\Lambda\in\mathcal{C}^\infty$, since any fixed local observable
eventually lies in the lower half of $\Lambda$, where $c_\Lambda$ acts trivially. 

However, if $b$ is a single-site observable with $[a,b]\neq0$, translated to
infinity (with $x_\Lambda$ of maximal norm, i.e.\ $b$ placed at the site $\max\Lambda$), then the ensuing family $(b_\Lambda)_\Lambda$ satisfies
$\|[c_\Lambda,b_\Lambda]\|_\Lambda=\|[a,b]\|\neq0$ for all large
$\Lambda$, so $[c_\Lambda]_\Lambda$ and $[b_\Lambda]_\Lambda$ do not commute in $[\mathcal{C}]^\infty$.
\hfill$\diamond$
\end{example}

\noindent
This raises the natural question of characterizing the center of $[\mathcal{C}]^\infty$,
which, for non-commutative $\mathcal B$, is a proper commutative $C^*$-subalgebra.
For quantum spin systems, i.e.\ $\mathcal B=M_\kappa(\mathbb C)$, this discussion is postponed to Section\ref{sec:subalgebras}.

\section{Non separability}\label{sec:non-separability}
In this section we prove that $[\mathcal{C}]^\infty$ is not separable. To this avail we need the following preliminary results.
\begin{lemma}\label{lemma insiemi infinitamente diversi}
Let $\mathcal{P}(\mathbb{N})$ be the power set of $\mathbb{N}$, and let $A,B\in\mathcal{P}(\mathbb{N})$. Consider the relation $A\mathrel\sim_{\rm fin}B$ if and only if $\#(A\triangle B)<\infty$, where $A\triangle B$ is the symmetric difference. Define $\mathcal{P}_I(\mathbb{N}):=\mathcal{P}(\mathbb{N})/\mathrel\sim_{\rm fin}$. Then $\mathcal{P}_I(\mathbb{N})$ is uncountable.
\end{lemma}

\begin{proof}
The relation $\sim_{\rm fin}$ is clearly reflexive and symmetric, and it is transitive since
$A\triangle C\subseteq(A\triangle B)\cup(B\triangle C)$. The family $\mathcal P_{\mathcal F}(\mathbb N)$
of finite subsets of $\mathbb N$ is countable, being the union over $n\in\mathbb N$ of the finite
sets $\mathcal P(\{0,\dots,n\})$. For a class $c$ and fixed $A\in c$, the map
$c\to\mathcal P_{\mathcal F}(\mathbb N)$, $B\mapsto A\triangle B$, is well defined, since
$A\sim_{\rm fin}B$ for all $B\in c$, and injective, since $A\triangle(A\triangle B)=B$. Hence every
class is countable. If $\mathcal P_I(\mathbb N)$ were countable, then $\mathcal P(\mathbb N)$, being the union of the classes, would be a countable union of countable
sets, hence countable, contradicting Cantor's theorem. Thus $\mathcal P_I(\mathbb N)$ is uncountable.
\end{proof}

\begin{lemma}\label{Lemma:unc}
Let $C\colon\mathcal{P}_I(\mathbb{N})\to\mathcal{P}(\mathbb{N})$ be a choice function,
i.e.\ $C(c)\in c$ for every $c\in\mathcal{P}_I(\mathbb{N})$, and define
$\mathcal{S}_C:=\{s\colon\mathbb{N}\to\{0,1\}\;|\;s=\chi_T\text{ with }T\in C(\mathcal{P}_I(\mathbb{N}))\}$,
where $C(\mathcal{P}_I(\mathbb{N}))$ denotes the range of $C$ and $\chi_T$ the
characteristic function of $T$,  i.e.
$\chi_T(n)=1$ if $n\in T$ and $\chi_T(n)=0$ otherwise. Then $\mathcal{S}_C$ is uncountable, and
$\limsup_n|s(n)-s'(n)|=1$ for all $s\neq s'$ in $\mathcal{S}_C$.
\end{lemma}

\begin{proof}
Since $C(c)\in c$ and distinct classes are disjoint, $C$ is injective. Since
moreover $T\mapsto\chi_T$ is injective, (\ref{lemma insiemi infinitamente diversi})~Lemma
implies that $\mathcal{S}_C$ is uncountable.

Let $s=\chi_T\neq s'=\chi_{T'}$ in $\mathcal{S}_C$, with $T=C(c)$ and $T'=C(c')$. Since $s\neq s'$, it holds
$T\neq T'$, and thus also $c\neq c'$, that is, $T\not\sim_{\rm fin}T'$, so $T\triangle T'$ is infinite.
Hence $|s(n)-s'(n)|=\chi_{T\triangle T'}(n)=1$ for infinitely many $n$, and since
$|s(n)-s'(n)|\in\{0,1\}$ for all $n$, we obtain $\limsup_n|s(n)-s'(n)|=1$.
\end{proof}
\noindent
The previous two lemmata allow us to prove that $[\mathcal{C}]^\infty$ is not separable.

\begin{proposition}\label{prop:non-separable}
Let $\Gamma$ be countably infinite. Then $[\mathcal{C}]^\infty$ is not separable.
\end{proposition}

\begin{proof}
Fix a choice function $C$ as in (\ref{Lemma:unc})~Lemma, let $e\colon\Gamma\to\mathbb{N}$ be a
bijection, and fix $a\in\mathcal{B}$ with $\|a\|=1$. For $\Lambda\Subset\Gamma$,
$\Lambda\neq\emptyset$, let $x(\Lambda)\in\Lambda$ be the point with
$e(x(\Lambda))=\max e(\Lambda)$. For $s\in\mathcal{S}_C$ define the bounded net
$(b^s_\Lambda)_\Lambda$ by $b^s_\emptyset:=0$ and
$$
b^s_\Lambda:=s\big(e(x(\Lambda))\big)\,a\otimes\mathbf{1}_{\Lambda\setminus\{x(\Lambda)\}},
$$
with $a$ at site $x(\Lambda)$. Let $\Lambda_0\Subset\Gamma$ and $b\in\mathcal{B}_{\Lambda_0}$.

If $\Lambda_0=\emptyset$, then $\iota_{\Lambda_0}(b)$ is a scalar family and commutes with
$(b^s_\Lambda)_\Lambda$. Otherwise $[b^s_\Lambda,\iota_{\Lambda_0}(b)_\Lambda]=0$ whenever
$\Lambda\supseteq\Lambda_0\cup\{e^{-1}(\max e(\Lambda_0)+1)\}$, since then
$x(\Lambda)\notin\Lambda_0$. Since $\mathcal B_{\rm loc}$ is the linear span of the local families, it follows by linearity
that $[(b^s_\Lambda)_\Lambda,x]\in\mathcal I$ for all $x\in\mathcal B_{\rm loc}$. Thus
$(b^s_\Lambda)_\Lambda\in\mathcal{C}^\infty$ and
$b^s:=q\big((b^s_\Lambda)_\Lambda\big)\in[\mathcal{C}]^\infty$.

We claim that  for $s\neq s'$ in $\mathcal{S}_C$
$$\|b^s-b^{s'}\|=1.$$
For every,
$\Lambda\neq\emptyset$, clearly we have
$$\|b^s_\Lambda-b^{s'}_\Lambda\|_\Lambda=|s(e(x(\Lambda)))-s'(e(x(\Lambda)))|\,\|a\|\leq1.
$$
Let now $\Lambda_n:=e^{-1}(\{0,\dots,n\})$. Then $x(\Lambda_n)=e^{-1}(n)$, so
$\|b^s_{\Lambda_n}-b^{s'}_{\Lambda_n}\|_{\Lambda_n}=|s(n)-s'(n)|$. Since $(\Lambda_n)_n$ is
cofinal in the net of finite subsets of $\Gamma$, the previous inequality and
(\ref{Lemma:unc})~Lemma give
$$
1\geq\|b^s-b^{s'}\|=\limsup_{\Lambda\nearrow\Gamma}\|b^s_\Lambda-b^{s'}_\Lambda\|_\Lambda
\geq\limsup_n|s(n)-s'(n)|=1.
$$
This proves the claim.

To conclude the proof, let $D^s:=\{y\in[\mathcal{C}]^\infty\mid\|b^s-y\|<\tfrac12\}$ for
$s\in\mathcal S_C$. These balls are pairwise disjoint: if $y\in D^s\cap D^{s'}$, then
$\|b^s-b^{s'}\|\leq\|b^s-y\|+\|y-b^{s'}\|<1$, so $s=s'$ by the claim. Any dense subset $D\subset[\mathcal{C}]^\infty$ meets every $D^s$. Choosing $y_s\in D\cap D^s$ for each $s$ gives a map $s\mapsto y_s$ from
$\mathcal S_C$ into $D$, which is injective since the balls $D^s$ are pairwise disjoint.
Since $\mathcal S_C$ is uncountable by (\ref{Lemma:unc})~Lemma, so is $D$. Hence no dense subset
of $[\mathcal{C}]^\infty$ is countable, i.e.\ $[\mathcal{C}]^\infty$ is not separable.
\end{proof}

\section{States}\label{sec:states}
In this section we relate the algebra of global observables to the familiar state-dependent notions of statistical mechanics. In
Section \ref{sec:preliminaries-states} we recall the center and the algebra at infinity of a state on the quasi-local algebra, and we compare the algebras $[\mathcal{B}_{\Lambda^c}]$ of observables outside $\Lambda$, from which the algebra at infinity is built, with the representation-free algebras $q(\mathcal{C}^\infty_\Lambda)$. In Section \ref{sec:clustering-primary} we show that, for quantum spin systems, a state on the quasi-local algebra is primary if and
only if its limit extensions to $[\mathcal{B}]_\sim$, obtained along cofinal ultrafilters, are clustering with respect to $[\mathcal{C}]^\infty$.

\subsection{Preliminaries}\label{sec:preliminaries-states}
In this subsection we briefly recall the well-known state-dependent construction
of the so-called ``center'' and the ``algebra at infinity''
\cite{Bratteli_Robinson_1981_I}. To each finite region $\Lambda\Subset\Gamma$, the
complement $\Lambda^c:=\Gamma\setminus\Lambda$ induces the $C^*$-subalgebra
$$
[\mathcal{B}_{\Lambda^c}]:=\overline{q\big(\mathcal B_{{\rm loc},\Lambda^c}\big)}\subset[\mathcal{B}]^\infty
$$
of the quasi-local algebra, where $\mathcal B_{{\rm loc},\Lambda^c}\subset\mathcal B_{\rm loc}$ denotes
the $*$-subalgebra generated by the local families $\iota_\Delta(b)$ with
$\Delta\Subset\Lambda^c$ and $b\in\mathcal B_\Delta$, i.e.\ the local observables supported
outside $\Lambda$.
Given a state $\omega$ on $[\mathcal{B}]^\infty$ with GNS triple
$(\pi_\omega,\mathcal H_\omega,\Omega_\omega)$, one assigns to it two von Neumann algebras:
\begin{itemize}
\item the \textbf{center}
$\mathcal{B}_\omega^c:=(\pi_\omega([\mathcal{B}]^\infty))''\cap(\pi_\omega([\mathcal{B}]^\infty))'$;
\item the \textbf{algebra at infinity}
$\mathcal{B}_\omega^\infty:=\bigcap_{\Lambda\Subset\Gamma}(\pi_\omega([\mathcal{B}_{\Lambda^c}]))''$,
\end{itemize}
where $(\cdot)'$ and $(\cdot)''$ denote the commutant and
double commutant in $B(\mathcal{H}_\omega)$, the algebra of bounded operators on
$\mathcal{H}_\omega$. In particular, the algebra at infinity contains weak limits of macroscopic averages \cite{Bratteli_Robinson_1981_I}, whereas their state-independent counterparts in $[\mathcal C]^\infty$ are discussed in Section \ref{sec:subalgebras}. In addition, if the algebra
at infinity is trivial, the state $\omega$ can be identified with a pure thermodynamic phase; see e.g.\ \cite[Chapter~8]{Landsman_2017} for a comprehensive discussion.
\\\\
To make a comparison with the setting developed in this work, notice that if $\mathcal B$ is unital with trivial center (e.g.\ $\mathcal B$ simple, or $\mathcal B=M_\kappa(\mathbb C)$), the algebra $[\mathcal{B}_{\Lambda^c}]$ can be rewritten as
$$
[\mathcal{B}_{\Lambda^c}]
=\overline{q\big(\mathcal B_{\rm loc}\cap\mathcal C^\infty_\Lambda\big)}
=\overline{q(\mathcal B_{\rm loc})\cap q(\mathcal C^\infty_\Lambda)},
$$
i.e.\ it is obtained from $q(\mathcal{C}^\infty_\Lambda)$ by restricting to local families.
Indeed, the second equality holds since $\mathcal I\subset\mathcal C^\infty_\Lambda$. 

For the first equality,  note that $\mathcal B_{{\rm loc},\Lambda^c}\subset\mathcal B_{\rm loc}\cap\mathcal C^\infty_\Lambda$,
since local families supported in $\Lambda^c$ commute exactly with $\iota_\Lambda(b)$. 

For the reverse inclusion, note first that every $x\in\mathcal B_{\rm loc}$ agrees with a single
local family $\iota_{\Lambda_0}(a)$, $a\in\mathcal B_{\Lambda_0}$, at all $\Delta\supseteq\Lambda_0$,
so $q(x)=q(\iota_{\Lambda_0}(a))$, and $x\in\mathcal C^\infty_\Lambda$ if and only if
$\iota_{\Lambda_0}(a)\in\mathcal C^\infty_\Lambda$. It therefore suffices to determine which local
families lie in $\mathcal C^\infty_\Lambda$. For $\Delta\supseteq\Lambda_0\cup\Lambda$ and
$b\in\mathcal B_\Lambda$,
$$
[\iota_{\Lambda_0}(a)_\Delta,\iota_\Lambda(b)_\Delta]
=\iota_{\Lambda_0\cup\Lambda,\Delta}\big([\iota_{\Lambda_0,\Lambda_0\cup\Lambda}(a),\iota_{\Lambda,\Lambda_0\cup\Lambda}(b)]\big),
$$
whose norm does not depend on $\Delta$, the embeddings being isometric. Hence
$\iota_{\Lambda_0}(a)\in\mathcal C^\infty_\Lambda$ if and only if $\iota_{\Lambda_0,\Lambda_0\cup\Lambda}(a)$
commutes with $\mathcal B_\Lambda\otimes\mathbf 1$ in
$\mathcal B_{\Lambda_0\cup\Lambda}=\mathcal B_\Lambda\otimes\mathcal B_{\Lambda_0\setminus\Lambda}$.
If we write $Z(\mathcal{B}_\Lambda)$ for the center of $\mathcal{B}_\Lambda$ and $Z(\mathcal{B})$ for the center of $\mathcal{B}$, then by \cite[Cor.1]{HaydonWassermann1973}, 
$Z(\mathcal B_\Lambda)=Z(\mathcal B)^{\otimes\Lambda}=\mathbb C\mathbf 1$, and by
\cite[Thm.~1]{HaydonWassermann1973} the relative commutant of $\mathcal B_\Lambda\otimes\mathbf 1$ in
$\mathcal B_\Lambda\otimes\mathcal B_{\Lambda_0\setminus\Lambda}$ is
$Z(\mathcal B_\Lambda)\otimes\mathcal B_{\Lambda_0\setminus\Lambda}=\mathbf 1\otimes\mathcal B_{\Lambda_0\setminus\Lambda}$.
Hence $\iota_{\Lambda_0}(a)\in\mathcal C^\infty_\Lambda$ if and only if
$a=\iota_{\Lambda_0\setminus\Lambda,\Lambda_0}(a')$ with $a'\in\mathcal B_{\Lambda_0\setminus\Lambda}$. In
 that case $q(x)=q(\iota_{\Lambda_0\setminus\Lambda}(a'))\in q(\mathcal B_{{\rm loc},\Lambda^c})$.
In summary, $q(\mathcal B_{\rm loc}\cap\mathcal C^\infty_\Lambda)=q(\mathcal B_{{\rm loc},\Lambda^c})$, and
taking closures gives the claim.
\\\\
\noindent
If $\mathcal{B}$ is separable, $[\mathcal{B}_{\Lambda^c}]$ is strictly smaller than
$q(\mathcal{C}^\infty_\Lambda)$, as the following proposition shows.
\begin{proposition}\label{prop:strict-inclusion}
Let $\Gamma$ be countably infinite and let $\mathcal{B}$ be separable. Then for
every $\Lambda\Subset\Gamma$,
$$
[\mathcal{B}_{\Lambda^c}]\subsetneq q(\mathcal{C}^\infty_\Lambda).
$$
\end{proposition}

\begin{proof}
As shown above, $\mathcal B_{{\rm loc},\Lambda^c}\subseteq\mathcal C^\infty_\Lambda$, hence
$q(\mathcal B_{{\rm loc},\Lambda^c})\subseteq q(\mathcal{C}^\infty_\Lambda)$. Since
$q(\mathcal{C}^\infty_\Lambda)$ is closed by (\ref{lem:q-Cinfty-lambda-closed})~Lemma, we obtain
$[\mathcal{B}_{\Lambda^c}]\subseteq q(\mathcal{C}^\infty_\Lambda)$.  It remains to prove that the inclusion is strict.

To this avail, notice that, since every element of
$\mathcal B_{{\rm loc},\Lambda^c}$ is a finite linear combination of local families supported in
$\Lambda^c$, it therefore agrees, at all $\Delta\supseteq\Lambda'$, with a single local family
$\iota_{\Lambda'}(a)$, where $\Lambda'\Subset\Lambda^c$ is the union of the regions involved. Hence
$$
q(\mathcal B_{{\rm loc},\Lambda^c})=\bigcup_{\Lambda'\Subset\Lambda^c}\Phi(\mathcal B_{\Lambda'}),
$$
where $\Phi$ is the isometric $*$-homomorphism from (\ref{prop:quasi-local in quotient})~Proposition.
Since $\mathcal{B}$ is separable, each $\mathcal{B}_{\Lambda'}$ is separable, and we may choose a countable dense
subset $\mathcal{D}_{\Lambda'}\subset\mathcal{B}_{\Lambda'}$ for every $\Lambda'\Subset\Lambda^c$. Since $\Phi$
is isometric, $\Phi(\mathcal D_{\Lambda'})$ is dense in $\Phi(\mathcal B_{\Lambda'})$. Since $\Gamma$ is
countable, there are countably many $\Lambda'\Subset\Lambda^c$, so
$\bigcup_{\Lambda'\Subset\Lambda^c}\Phi(\mathcal D_{\Lambda'})$ is a countable dense subset of
$q(\mathcal B_{{\rm loc},\Lambda^c})$, hence of its closure $[\mathcal{B}_{\Lambda^c}]$.
Thus $[\mathcal{B}_{\Lambda^c}]$ is separable.

On the other hand, $\mathcal{C}^\infty=\bigcap_{\Lambda''\Subset\Gamma}\mathcal{C}^\infty_{\Lambda''}
\subseteq\mathcal{C}^\infty_\Lambda$, so $q(\mathcal{C}^\infty_\Lambda)$ contains $[\mathcal{C}]^\infty$,
which is non-separable by (\ref{prop:non-separable})~Proposition. Therefore,  $q(\mathcal{C}^\infty_\Lambda)$ is not separable, and the inclusion
is strict. 
\end{proof}

\noindent
\subsection{Clustering and primary states}\label{sec:clustering-primary}
(\ref{prop:strict-inclusion})~Proposition shows that the representation-free algebras $q(\mathcal{C}^\infty_\Lambda)$ are much larger than the algebras $[\mathcal{B}_{\Lambda^c}]$ from which the algebra at infinity is built: for separable $\mathcal{B}$ the former are non-separable, whereas the latter are separable. Being moreover state independent, $[\mathcal{C}]^\infty$ is a natural candidate for describing global observables in statistical mechanics. 
In order to study expectation values of these observables, we consider states on $[\mathcal{B}]_\sim$. We first need the following definition.
 
\begin{definition}\label{def:clustering}
A state $\omega$ on $[\mathcal{B}]_\sim$ is called \textbf{clustering} (for
$[\mathcal{B}]^\infty$ and $[\mathcal{C}]^\infty$) if
$\omega(bc)=\omega(b)\,\omega(c)$ for all $b\in[\mathcal{B}]^\infty$ and
$c\in[\mathcal{C}]^\infty$.  A state $\varphi$ on $[\mathcal{B}]^\infty$ with GNS
representation $(\pi_\varphi,\mathcal{H}_\varphi,\Omega_\varphi)$ is called
\textbf{primary} if $\pi_\varphi([\mathcal{B}]^\infty)''$ is a factor, i.e.\ if
$\mathcal{B}_\varphi^c=\mathbb{C}\mathbf{1}$.
\hfill$\diamond$
\end{definition}
\noindent
  For states $\varphi$ on the quasi-local algebra it is well known that the
   algebra at infinity $\mathcal{B}^\infty_\varphi$ is trivial if and only if $\varphi$
   has the \textbf{uniform clustering property}: for every $a\in[\mathcal{B}]^\infty$ and
   $\varepsilon>0$ there is $\Lambda\Subset\Gamma$ with
   $|\varphi(ab)-\varphi(a)\varphi(b)|\le\varepsilon\|b\|$ for all
   $b\in[\mathcal{B}_{\Lambda^c}]$ \cite{Bratteli_Robinson_1981_I}; in particular, since $\mathcal B^\infty_\varphi\subseteq\mathcal B^c_\varphi$, primary
   states have this property. For a state $\omega$ on $[\mathcal{B}]_\sim$ with GNS
   representation $(\pi,\mathcal{H},\Omega)$, clustering in the sense of
   (\ref{def:clustering})~Definition only involves the compression of $\pi(c)$ to the subspace
   $\overline{\pi([\mathcal{B}]^\infty)\Omega}$, which in general is a proper subspace
   of $\mathcal{H}$: the vector $\Omega$ is cyclic for
$\pi([\mathcal B]_\sim)$, but need not be cyclic for $\pi([\mathcal{B}]^\infty)$.
This motivates the following construction, i.e. ``The canonical subrepresentation'', introduced in the next paragraph.

\subsubsection{The canonical subrepresentation}
Let $\omega$ be a state on $[\mathcal{B}]_\sim$ with GNS representation $(\pi,\mathcal{H},\Omega)$, let
$\mathcal{K}:=\overline{\pi([\mathcal{B}]^\infty)\Omega}$ and let $P$ be the orthogonal projection onto
$\mathcal{K}$. By (\ref{lem:subrep})~Lemma below, $\mathcal K$ is invariant under
$\pi([\mathcal B]^\infty)$, and the restriction $b\mapsto\pi(b)|_{\mathcal K}$, the
\emph{canonical subrepresentation}, is unitarily equivalent to the GNS representation of
$\omega|_{[\mathcal B]^\infty}$. For $c\in[\mathcal{C}]^\infty$ define then the compression
$$
T_c:=P\,\pi(c)|_{\mathcal{K}}\in B(\mathcal{K}).
$$
In terms of these compressions, clustering takes a simple form (see (\ref{lem:clustering-compression})~Lemma).

\begin{lemma}\label{lem:subrep}
Let $\varphi:=\omega|_{[\mathcal{B}]^\infty}$ with GNS representation
$(\pi_\varphi,\mathcal{H}_\varphi,\Omega_\varphi)$. Then $\Omega\in\mathcal{K}$,
$\mathcal{K}$ is invariant under $\pi([\mathcal{B}]^\infty)$,
$P\in\pi([\mathcal{B}]^\infty)'$, and there is a unitary
$V\colon\mathcal{H}_\varphi\to\mathcal{K}$ with $V\Omega_\varphi=\Omega$ and
$V\pi_\varphi(x)=\pi(x)V$ for all $x\in[\mathcal{B}]^\infty$.
\end{lemma}

\begin{proof}
Since $\mathbf 1\in[\mathcal{B}]^\infty$ and $\pi$ is unital, $\Omega=\pi(\mathbf 1)\Omega\in\mathcal{K}$.
For $b,b'\in[\mathcal B]^\infty$ we have $\pi(b)\pi(b')\Omega=\pi(bb')\Omega$, so $\pi(b)$ leaves the
dense subspace $\pi([\mathcal{B}]^\infty)\Omega$ of $\mathcal K$ invariant, and hence, by continuity,
$\mathcal{K}$ itself. Since $\pi([\mathcal{B}]^\infty)$ is self-adjoint, $\mathcal{K}$ is reducing,
i.e.\ $P\in\pi([\mathcal{B}]^\infty)'$. Next, for $b\in[\mathcal B]^\infty$,
$$\|\pi(b)\Omega\|^2=\omega(b^*b)=\varphi(b^*b)=\|\pi_\varphi(b)\Omega_\varphi\|^2.
$$
Applied to
differences $b-b'$, this shows that the map $$\pi_\varphi(b)\Omega_\varphi\mapsto\pi(b)\Omega$$ is well
defined, and it is linear and isometric on the dense subspace $\pi_\varphi([\mathcal B]^\infty)\Omega_\varphi$
of $\mathcal H_\varphi$.  It extends to a unitary
 $V\colon\mathcal{H}_\varphi\to\mathcal{K}$ with
$V\Omega_\varphi=\Omega$. Finally,
$$V\pi_\varphi(b)\pi_\varphi(b')\Omega_\varphi=\pi(bb')\Omega=\pi(b)V\pi_\varphi(b')\Omega_\varphi$$
gives $V\pi_\varphi(b)=\pi(b)V$ on a dense set, hence everywhere by continuity.
\end{proof}

\begin{lemma}\label{lem:clustering-compression}
A state $\omega$ on $[\mathcal{B}]_\sim$ is clustering if and only if
$T_c=\omega(c)\mathbf{1}_{\mathcal{K}}$ for every $c\in[\mathcal{C}]^\infty$.
\end{lemma}
 
\begin{proof}
Let $b,b'\in[\mathcal{B}]^\infty$ and $c\in[\mathcal{C}]^\infty$. Since
$\pi(b)\Omega\in\mathcal{K}$ and $c$ commutes with $b'$,
$$
\langle\pi(b)\Omega,T_c\pi(b')\Omega\rangle
=\langle\pi(b)\Omega,\pi(c)\pi(b')\Omega\rangle
=\omega(b^*cb')=\omega(b^*b'\,c),
$$
using  $P^*=P$ and $P\pi(b)\Omega=\pi(b)\Omega$.
If $\omega$ is clustering, the right-hand side equals
$\omega(c)\langle\pi(b)\Omega,\pi(b')\Omega\rangle$. As the vectors $\pi(b)\Omega$
are dense in $\mathcal{K}$ and $T_c$ is bounded, $T_c=\omega(c)\mathbf{1}_{\mathcal{K}}$.
Conversely, if $T_c=\omega(c)\mathbf{1}_{\mathcal{K}}$, then taking $b=\mathbf{1}$
gives $\omega(b'c)=\omega(c)\omega(b')$ for all $b'\in[\mathcal{B}]^\infty$.
\end{proof}

\subsubsection{Limit states}
To evaluate global observables in a state $\varphi$ on $[\mathcal B]^\infty$, we extend $\varphi$ to
$[\mathcal B]_\sim$ by limits of the local expectation values $\varphi_\Delta(a_\Delta)$. Since these
need not exist along the net $\Delta\nearrow\Gamma$, we take them along cofinal ultrafilters,
introduced below. For the resulting extensions, the compressions of global observables
turn out to lie in the center of the GNS representation of $\varphi$ (see (\ref{lem:Tc-central})~Lemma).
\\\\
\noindent
For $K \in \mathcal{F}$ (the set of finite subsets of $\Gamma$ introduced in \S \ref{sec:full}) we define the \emph{tail}
$$\mathcal{T}_K := \{\Delta \in \mathcal{F} : \Delta \supseteq K\}.
$$
Since $\mathcal{T}_{K_1}\cap\dots\cap\mathcal{T}_{K_n}=\mathcal{T}_{K_1\cup\dots\cup K_n}\neq\emptyset$,
the tails $\mathcal{T}_K$ have the finite intersection property, so by the
ultrafilter lemma there exist ultrafilters $\mathcal{U}$ on $\mathcal{F}$ with
$\mathcal{T}_K\in\mathcal{U}$ for all $K\in\mathcal{F}$
(see e.g.\ \cite{Bourbaki_GT}). In the sequel we call such $\mathcal{U}$ \textbf{cofinal}. 
Every limit along the net $\Delta \nearrow \Gamma$ is then also the limit along $\mathcal{U}$ as the following remark shows.

\begin{remark}\label{rmk:along U}
For a bounded function $f\colon\mathcal F\to\mathbb C$ one writes $\lim_{\mathcal U}f=L$ if
$\{\Delta\in\mathcal F:|f(\Delta)-L|<\varepsilon\}\in\mathcal U$ for every $\varepsilon>0$.
Since $f(\mathcal F)$ lies in a compact disc and $\mathcal U$ is an ultrafilter, $\lim_{\mathcal U}f$
exists for every bounded $f$, and it is unique since disjoint sets cannot both belong to
$\mathcal U$. Since $\mathcal U$ contains all tails $\mathcal T_K$ and is closed under supersets,
$\lim_{\mathcal U}f=\lim_{\Delta\nearrow\Gamma}f$ whenever the latter exists, i.e., every limit
along the net $\Delta\nearrow\Gamma$ is also the limit along $\mathcal U$.
\hfill$\diamond$
\end{remark}

\begin{lemma}\label{lem:limit-state}
Let $\varphi$ be a state on $[\mathcal{B}]^\infty$ and $\mathcal{U}$ a cofinal
ultrafilter on $\mathcal{F}$. For $\Delta\in\mathcal F$ let
$\varphi_\Delta:=\varphi\circ\Phi|_{\mathcal B_\Delta}$, a state on $\mathcal B_\Delta$, with $\Phi$ as in
(\ref{prop:quasi-local in quotient})~Proposition. Then
$$
\omega_{\mathcal{U}}\big(q(a)\big):=\lim_{\mathcal{U}}\varphi_\Delta(a_\Delta),
\qquad a=(a_\Delta)_\Delta\in\prod_{\Delta\Subset\Gamma}\mathcal{B}_\Delta ,
$$
is a well-defined state on $[\mathcal{B}]_\sim$ with
$\omega_{\mathcal{U}}|_{[\mathcal{B}]^\infty}=\varphi$.
\end{lemma}

\begin{proof}
Since $|\varphi_\Delta(a_\Delta)|\le\|a_\Delta\|\le\|a\|_\infty$, the limit along the
ultrafilter exists by the previous remark. If $a\in\mathcal{I}$ and $\varepsilon>0$, there is $K$ with $\|a_\Delta\|<\varepsilon$
for all $\Delta\in\mathcal{T}_K\in\mathcal{U}$, so $|\lim_{\mathcal{U}}\varphi_\Delta(a_\Delta)|\leq\varepsilon$.
Hence $\omega_{\mathcal{U}}$ is well defined on the quotient.

It is linear and $\omega_{\mathcal{U}}(\mathbf{1})=1$, since $\Phi(\mathbf 1)=\mathbf 1$.
In addition it is positive: if $q(a)\geq0$, then $q(a)=q(x)^*q(x)=q(x^*x)$ for some $x\in\prod_{\Delta\Subset\Gamma}\mathcal B_\Delta$,
and 
$$\omega_{\mathcal{U}}(q(a))=\lim_{\mathcal{U}}\varphi_\Delta(x_\Delta^*x_\Delta)\geq0.
$$
Thus, $\omega_{\mathcal{U}}$ is a state on $[\mathcal{B}]_\sim$.

Finally, if $b\in\mathcal{B}_{\Lambda_0}$, then for all $\Delta\in\mathcal{T}_{\Lambda_0}$ we have
$j_\Delta(\iota_{\Lambda_0,\Delta}(b))=j_{\Lambda_0}(b)$ in $\dot{\mathcal B}^\infty$, so
$\varphi_\Delta(\iota_{\Lambda_0}(b)_\Delta)=\varphi(\Phi(b))$. Since this holds for all $\Delta$ in
$\mathcal{T}_{\Lambda_0}\in\mathcal U$, we get $\omega_{\mathcal{U}}(\Phi(b))=\varphi(\Phi(b))$. By
density of $\Phi(\dot{\mathcal B}^\infty)=q(\mathcal B_{\rm loc})$ in $[\mathcal B]^\infty$ and
continuity, we conclude that $\omega_{\mathcal{U}}|_{[\mathcal{B}]^\infty}=\varphi$.
\end{proof}

\begin{lemma}\label{lem:Tc-central}
Let $\varphi$ be a state on $[\mathcal{B}]^\infty$, $\mathcal{U}$ a cofinal
ultrafilter, $\omega=\omega_{\mathcal{U}}$, and let $V$ be as in
(\ref{lem:subrep})~Lemma. Let $c=q\big((c_\Delta)_\Delta\big)$ with
$(c_\Delta)_\Delta\in\mathcal{C}^\infty$. Then
$$
V^*T_cV=\mathrm{w}\text{-}\lim_{\mathcal{U}}\pi_\varphi\big(\Phi(c_\Delta)\big)
\in \mathcal{B}_\varphi^c,
$$
where the limit is taken in the weak operator topology and $\Phi$ is the map of
(\ref{prop:quasi-local in quotient})~Proposition.
\end{lemma}

\begin{proof}
Let $b\in\mathcal{B}_{\Lambda_1}$, $b'\in\mathcal{B}_{\Lambda_2}$ and
$\Lambda:=\Lambda_1\cup\Lambda_2$. For $\Delta\in\mathcal{T}_\Lambda$, the
$\Delta$-component of $\iota_{\Lambda_1}(b)^*\,(c_\Delta)_\Delta\,\iota_{\Lambda_2}(b')$ is
$\iota_{\Lambda_1,\Delta}(b)^*\,c_\Delta\,\iota_{\Lambda_2,\Delta}(b')$, and since $\Phi$ is a
$*$-homomorphism on $\dot{\mathcal B}^\infty$, its image under $\Phi$ is $\Phi(b)^*\Phi(c_\Delta)\Phi(b')$.
Hence, by (\ref{lem:limit-state})~Lemma and (\ref{lem:subrep})~Lemma,
\begin{align}\label{eq:matrix-elements}
&\langle \pi_\varphi(\Phi(b))\Omega_\varphi,V^*T_cV\pi_\varphi(\Phi(b'))\Omega_\varphi\rangle=\langle V\pi_\varphi(\Phi(b))\Omega_\varphi,T_cV\pi_\varphi(\Phi(b'))\Omega_\varphi\rangle\nonumber\\&=\omega\big(\Phi(b)^*\,c\,\Phi(b')\big)
=\omega\Big(q\big(\iota_{\Lambda_1}(b)^*\,(c_\Delta)_\Delta\,\iota_{\Lambda_2}(b')\big)\Big)=\lim_{\mathcal{U}}\varphi\big(\Phi(b)^*\Phi(c_\Delta)\Phi(b')\big)
\nonumber\\&=\lim_{\mathcal{U}}\langle\pi_\varphi(\Phi(b))\Omega_\varphi,\pi_\varphi(\Phi(c_\Delta))\pi_\varphi(\Phi(b'))\Omega_\varphi\rangle.
\end{align}
The net $\pi_\varphi(\Phi(c_\Delta))$ is bounded by
$\sup_\Delta\|c_\Delta\|<\infty$, and \eqref{eq:matrix-elements} shows that the matrix elements converge along
$\mathcal{U}$ to those of the bounded operator $V^*T_cV$  with $b$ local.  By linearity this extends to their linear span, which is dense in $\mathcal H_\varphi$.

By a standard
$\varepsilon/3$-argument, $\pi_\varphi(\Phi(c_\Delta))\to V^*T_cV$ in the weak operator
topology along $\mathcal{U}$. Von Neumann's bicommutant theorem implies that $V^*T_cV$ lies in
$\pi_\varphi([\mathcal{B}]^\infty)''$.

Moreover, for $b\in[\mathcal{B}]^\infty$, using $P\in\pi([\mathcal{B}]^\infty)'$ and
$[\pi(c),\pi(b)]=0$,
$$
T_c\,\pi(b)|_{\mathcal{K}}=P\pi(c)\pi(b)|_{\mathcal{K}}=P\pi(b)\pi(c)|_{\mathcal{K}}
=\pi(b)P\pi(c)|_{\mathcal{K}}=\pi(b)|_{\mathcal{K}}\,T_c ,
$$
so $V^*T_cV\in\pi_\varphi([\mathcal{B}]^\infty)'$ by (\ref{lem:subrep})~Lemma. 
In summary,
$V^*T_cV\in\mathcal{B}_\varphi^c$.
\end{proof}

\noindent
\subsubsection{Characterization of primary states by clustering}
The following result is well-known and briefly recalled \cite[Thm. 2.6.10 and Example 4.2.12]{Bratteli_Robinson_1981_I}.
\begin{lemma}\label{lem:center-tail}
Let $\mathcal{B}=M_\kappa(\mathbb{C})$ and let $\varphi$ be a state on
$[\mathcal{B}]^\infty$. Then
$\mathcal{B}_\varphi^c=\bigcap_{\Lambda\Subset\Gamma}\pi_\varphi([\mathcal{B}_{\Lambda^c}])''$.
\hfill$\diamond$
\end{lemma} 
\medskip
\noindent
The main result of this paragraph provides a counterpart, in terms
of global observables, of the well-known equivalence between triviality of the algebra at
infinity and the uniform clustering property for states on the quasi-local algebra of a
quantum spin system, \cite{Powers1967}, \cite[Thm.~8.23]{Landsman_2017}. The ensuing result is stated by means of the following theorem.
\begin{theorem}\label{thm:primary-clustering}
Let $\Gamma$ be countably infinite, $\mathcal{B}=M_\kappa(\mathbb{C})$, and let
$\varphi$ be a state on $[\mathcal{B}]^\infty$. The following are equivalent:
\begin{enumerate}
\item[(1)]   $\varphi$ has the uniform
clustering property;
\item[(2)] $\varphi$ is primary;
\item[(3)] $\omega_{\mathcal{U}}$ is clustering for every cofinal ultrafilter $\mathcal{U}$;
\item[(4)] $\omega_{\mathcal{U}}$ is clustering for some cofinal ultrafilter $\mathcal{U}$.
\end{enumerate}
\end{theorem}
\begin{proof}
\textbf{(1)$\Leftrightarrow$(2).} As recalled in \S\ref{sec:clustering-primary}, $\varphi$ has the uniform
clustering property if and only if $\mathcal B^\infty_\varphi=\mathbb C\mathbf 1$ \cite{Bratteli_Robinson_1981_I}.
By (\ref{lem:center-tail})~Lemma, $\mathcal B^\infty_\varphi=\mathcal B^c_\varphi$, so this holds if and only if
$\varphi$ is primary.

\textbf{(2)$\Rightarrow$(3).} Let $\mathcal{U}$ be a cofinal ultrafilter and
$c\in[\mathcal{C}]^\infty=q(\mathcal{C}^\infty)$. By (\ref{lem:Tc-central})~Lemma,
$V^*T_cV\in \mathcal{B}_\varphi^c=\mathbb{C}\mathbf{1}$, so $T_c=\lambda\mathbf{1}_{\mathcal{K}}$ with
$\lambda=\langle\Omega,T_c\Omega\rangle=\omega_{\mathcal{U}}(c)$, since $\Omega\in\mathcal{K}$.
By (\ref{lem:clustering-compression})~Lemma, $\omega_{\mathcal{U}}$ is clustering.

\textbf{(3)$\Rightarrow$(4).} This is trivial.

\textbf{(4)$\Rightarrow$(2).} Suppose $\varphi$ is not primary and let $\mathcal{U}$ be any
cofinal ultrafilter. We show that $\omega_{\mathcal{U}}$ is not clustering. Choose
$z\in \mathcal{B}_\varphi^c\setminus\mathbb{C}\mathbf{1}$ with $\|z\|\le1$. Enumerate
$\Gamma=\{\gamma_1,\gamma_2,\dots\}$ and set $\Lambda_n:=\{\gamma_1,\dots,\gamma_n\}$.
Since $[\mathcal{B}]^\infty$ is separable, so is $\mathcal{H}_\varphi$, and we may fix a sequence
$(\xi_k)_k$ dense in its unit ball.

By (\ref{lem:center-tail})~Lemma, $z\in\pi_\varphi([\mathcal{B}_{\Lambda_n^c}])''$ for every
$n$. By Kaplansky's density theorem there is $a_n$ in the unit ball of
$\pi_\varphi([\mathcal{B}_{\Lambda_n^c}])$ with
$|\langle\xi_k,(a_n-z)\xi_l\rangle|<\tfrac1{2n}$ for all $k,l\le n$. Since
$[\mathcal{B}]^\infty$ is simple, $\pi_\varphi$ is isometric \cite{Blackadar_2006}, so
$a_n=\pi_\varphi(w_n)$ with $w_n\in[\mathcal{B}_{\Lambda_n^c}]$, $\|w_n\|\le1$. Approximating $w_n$ by
a local element supported in $\Lambda_n^c$, we obtain finite sets $F_n\subset\Lambda_n^c$ and
$y_n\in\mathcal{B}_{F_n}$ with $\|y_n\|\le1$ and $\|\Phi(y_n)-w_n\|<\tfrac1{2n}$, hence by the triangle inequality
$$
\big|\langle\xi_k,(\pi_\varphi(\Phi(y_n))-z)\xi_l\rangle\big|<\tfrac1n
\qquad\text{for all }k,l\le n.
$$
Therefore, since $(\xi_k)_k$ is dense in the unit ball, and the operators  $\pi_\varphi(\Phi(y_n))$ are uniformly bounded, $\pi_\varphi(\Phi(y_n))\to z$ in the weak operator topology.

For $\Delta\in\mathcal{F}$ let $n(\Delta)$ be the largest $n\ge0$ such that
$\Lambda_m\cup F_m\subseteq\Delta$ for all $1\le m\le n$. It is finite since $|\Lambda_n|=n\leq |\Delta|$.
Set $y_0:=0$, $F_0:=\emptyset$, and
$c_\Delta:=y_{n(\Delta)}\otimes\mathbf{1}_{\Delta\setminus F_{n(\Delta)}}\in\mathcal{B}_\Delta$. Then
$\|c_\Delta\|\le1$, and $n(\Delta)\ge N$ whenever
$\Delta\supseteq\bigcup_{m\le N}(\Lambda_m\cup F_m)$, so $n(\Delta)\to\infty$ along the net $\Delta\nearrow \Gamma$,
hence along $\mathcal{U}$ as in (\ref{rmk:along U})~Remark.

We now claim $(c_\Delta)_\Delta\in\mathcal{C}^\infty$. Since $\mathcal B_{\rm loc}$ is spanned by local
families, it suffices to consider $\iota_{\Lambda_0}(b)$ with $b\in\mathcal{B}_{\Lambda_0}$. Choose $N$
with $\Lambda_0\subseteq\Lambda_N$. For $\Delta\supseteq\bigcup_{m\le N}(\Lambda_m\cup F_m)$ we have
$n(\Delta)\ge N$, so
$F_{n(\Delta)}\subseteq\Lambda_{n(\Delta)}^c\subseteq\Lambda_N^c\subseteq\Lambda_0^c$. Hence, $c_\Delta$
and $\iota_{\Lambda_0}(b)_\Delta$ act on disjoint tensor factors and commute. Thus
$[c_\Delta,\iota_{\Lambda_0}(b)_\Delta]=0$ for all $\Delta$ in a tail, and $(c_\Delta)_\Delta\in\mathcal C^\infty$.

Let then $c:=q\big((c_\Delta)_\Delta\big)\in[\mathcal{C}]^\infty$. By (\ref{lem:Tc-central})~Lemma,
$$
V^*T_cV=\mathrm{w}\text{-}\lim_{\mathcal{U}}\pi_\varphi\big(\Phi(c_\Delta)\big)
=\mathrm{w}\text{-}\lim_{\mathcal{U}}\pi_\varphi\big(\Phi(y_{n(\Delta)})\big)=z\notin\mathbb{C}\mathbf{1},
$$
where the second equality uses $\Phi(c_\Delta)=\Phi(y_{n(\Delta)})$, and the third 
$\pi_\varphi(\Phi(y_n))\to z$ weakly, together with $n(\Delta)\to\infty$ along $\mathcal U$.
Hence, $T_c$ is not a multiple of $\mathbf{1}_{\mathcal{K}}$, and by
(\ref{lem:clustering-compression})~Lemma, $\omega_{\mathcal{U}}$ is not clustering. Since
$\mathcal{U}$ was arbitrary, (4) fails.
\end{proof}

\begin{remark}
The implications (2)$\Rightarrow$(1) and (2)$\Rightarrow$(3) hold for an arbitrary unital single-site
algebra $\mathcal{B}$. The assumption $\mathcal B=M_\kappa(\mathbb C)$ enters only through
(\ref{lem:center-tail})~Lemma, used in (1)$\Rightarrow$(2) and in (4)$\Rightarrow$(2), through the simplicity of $[\mathcal B]^\infty$ and the separability of
$\mathcal H_\varphi$. For a general state $\omega$ on $[\mathcal{B}]_\sim$ with
$\varphi:=\omega|_{[\mathcal{B}]^\infty}$, the argument of (\ref{lem:Tc-central})~Lemma still yields
$V^*T_cV\in\pi_\varphi([\mathcal{B}]^\infty)'$, but the inclusion
$V^*T_cV\in\pi_\varphi([\mathcal{B}]^\infty)''$ relies on the specific form of $\omega_{\mathcal{U}}$,
so the proof does not extend to arbitrary extensions of $\varphi$. If $\varphi$ is pure, however,
$\pi_\varphi([\mathcal{B}]^\infty)'=\mathbb{C}\mathbf{1}$, so $V^*T_cV$, and hence $T_c$, is a multiple
of the identity for every $c\in[\mathcal C]^\infty$, so that every extension of $\varphi$ to
$[\mathcal{B}]_\sim$ is clustering by (\ref{lem:clustering-compression})~Lemma.
\hfill$\diamond$
\end{remark}

\begin{corollary}\label{cor:center-realized}
Let $\Gamma$ be countably infinite, $\mathcal B=M_\kappa(\mathbb C)$, $\varphi$ a state on $[\mathcal B]^\infty$ and
$\mathcal U$ a cofinal ultrafilter, and let $V$ and $T_c$ be as in (\ref{lem:subrep}) and (\ref{lem:Tc-central})~Lemmas for $\omega=\omega_{\mathcal U}$. Then the linear map $c\mapsto V^*T_cV$ sends
$[\mathcal C]^\infty$ onto $\mathcal{B}_\varphi^c$.
\end{corollary}
\begin{proof}
By (\ref{lem:Tc-central})~Lemma the map takes values in $\mathcal{B}_\varphi^c$, and $0$ is the image of
$c=0$. If $z\in \mathcal{B}_\varphi^c\setminus\{0\}$, the construction in the proof of
(4)$\Rightarrow$(2) of (\ref{thm:primary-clustering})~Theorem, applied to $z/\|z\|$, yields
$c\in[\mathcal C]^\infty$ with $V^*T_cV=z/\|z\|$ (and does not use that
$z\notin\mathbb C\mathbf 1$). By linearity, $V^*T_{\|z\|c}V=z$.
\end{proof}

(\ref{thm:primary-clustering})~Theorem can be seen as a counterpart of Powers' theorem
\cite{Powers1967}, in which approximate decorrelation from observables localized far away is
replaced by exact factorization with respect to global observables. Moreover, (\ref{cor:center-realized})~Corollary shows that, for quantum spin systems, global observables realize the full center of the GNS representation of every state on the quasi-local algebra, via its limit extensions to $[\mathcal{B}]_\sim$.

\section{Commutative subalgebras of $[\mathcal C]^\infty$}\label{sec:subalgebras}

\subsection{The center of $\mathcal C^\infty$ and $[\mathcal C]^\infty$}
Our first result is an explicit description of the center $Z(\mathcal C^\infty)$ of $\mathcal C^\infty$, focusing only on the case $\mathcal{B}=M_\kappa(\mathbb{C})$ and $\Gamma$ countably infinite. To this avail, let $\ell^\infty(\mathcal F)$ denote the $C^*$-algebra of bounded functions $\lambda\colon\mathcal F\to\mathbb C$,
$\Delta\mapsto\lambda_\Delta$. 
\begin{proposition}\label{lemma:center-scalars}
Let $\Gamma$ be countably infinite and $\mathcal{B}=M_\kappa(\mathbb{C})$. Then
$$
Z(\mathcal{C}^\infty)=\big\{(\lambda_\Delta\mathbf{1}_\Delta)_{\Delta\in\mathcal{F}}:\
(\lambda_\Delta)_\Delta\in\ell^\infty(\mathcal{F})\big\},
$$
and $\lambda\mapsto(\lambda_\Delta\mathbf{1}_\Delta)_\Delta$ is an isometric
$*$-isomorphism $\ell^\infty(\mathcal{F})\to Z(\mathcal{C}^\infty)$.
\end{proposition}

\begin{proof}
We first prove that scalar families are central. To this avail, let $(\lambda_\Delta)_\Delta\in\ell^\infty(\mathcal{F})$
and $s:=(\lambda_\Delta\mathbf{1}_\Delta)_\Delta$. Then $s$ is bounded, and
$[s_\Delta,x]=0$ for every $x\in\mathcal{B}_\Delta$ and every $\Delta$. In particular
$s\in\mathcal{C}^\infty$, and $s$ commutes with every element of $\mathcal{C}^\infty$,
since products in the full $C^*$-product are taken componentwise. Hence
$s\in Z(\mathcal{C}^\infty)$.

Subsequently, we demonstrate that central elements are scalar families with bounded coefficients. Indeed, let $z=(z_\Delta)_\Delta\in Z(\mathcal{C}^\infty)$,
and fix $\Delta_0\in\mathcal{F}$ and $x\in\mathcal{B}_{\Delta_0}$. Let $e_{\Delta_0}(x)$ be the
family with $x$ at $\Delta_0$ and $0$ elsewhere. By construction, $e_{\Delta_0}(x)$ vanishes on the tail
$\mathcal{T}_K=\{\Delta:\Delta\supseteq K\}$ for any finite $K\supsetneq\Delta_0$ (such $K$ exists since $\Gamma$ is infinite), so
$e_{\Delta_0}(x)\in\mathcal{I}\subseteq\mathcal{C}^\infty$. Since $z$ is
central, $0=[z,e_{\Delta_0}(x)]_{\Delta_0}=[z_{\Delta_0},x]$. As $x\in\mathcal{B}_{\Delta_0}$ was arbitrary,
$z_{\Delta_0}\in Z(\mathcal{B}_{\Delta_0})$. Since
$\mathcal{B}_{\Delta_0}$ is a full matrix algebra, its
center is $\mathbb{C}\mathbf{1}_{\Delta_0}$, so $z_{\Delta_0}=\lambda_{\Delta_0}\mathbf{1}_{\Delta_0}$.
For boundedness, use that $\sup_\Delta|\lambda_\Delta|=\sup_\Delta\|z_\Delta\|=\|z\|_\infty<\infty$, so that indeed
$(\lambda_\Delta)_\Delta\in\ell^\infty(\mathcal{F})$, as claimed.

We are now in a position to prove the isomorphism property. By the two steps above,
$$
Z(\mathcal{C}^\infty)=\{(\lambda_\Delta\mathbf{1}_\Delta)_\Delta\mid\lambda\in\ell^\infty(\mathcal{F})\},
$$
so the map $\lambda\mapsto(\lambda_\Delta\mathbf{1}_\Delta)_\Delta$ is onto $Z(\mathcal{C}^\infty)$. It is a
$*$-homomorphism, since operations are componentwise, and it is isometric, since
$\|(\lambda_\Delta\mathbf{1}_\Delta)_\Delta\|_\infty=\sup_\Delta|\lambda_\Delta|=\|\lambda\|_\infty$. Therefore
it is an isometric $*$-isomorphism $\ell^\infty(\mathcal{F})\to Z(\mathcal{C}^\infty)$.
\end{proof}

(\ref{lemma:center-scalars})~Proposition describes the center of $\mathcal C^\infty$, i.e.\ \emph{before} passing to
the quotient. Since $q\colon\mathcal C^\infty\to[\mathcal C]^\infty$ is surjective, $q(Z(\mathcal C^\infty))\subseteq
Z([\mathcal C]^\infty)$. However, $q(a)$ is central in $[\mathcal C]^\infty$ as soon as $a$ commutes with
$\mathcal C^\infty$ only asymptotically, i.e.\ $[a,c]\in\mathcal I$ for all $c\in\mathcal C^\infty$. Therefore, a priori the
center of the quotient could be larger. We show that this is not the case.

For $K\subseteq\Delta$ we identify
$\mathcal B_\Delta=\mathcal B_K\otimes\mathcal B_{\Delta\setminus K}$, so that $\iota_{K,\Delta}(b)=b\otimes\mathbf 1_{\Delta\setminus K}$ and
$\iota_{\Delta\setminus K,\Delta}(y)=\mathbf 1_K\otimes y$. Since
$\mathcal B=M_\kappa(\mathbb C)$, each $\mathcal B_\Delta\cong M_{\kappa^{|\Delta|}}(\mathbb C)$ is a full matrix algebra.
We put
$$
\mathcal I_{\mathbb C}:=\Big\{\lambda\in\ell^\infty(\mathcal F):\ \lim_{\Delta\nearrow\Gamma}\lambda_\Delta=0\Big\}
=\big\{\lambda\in\ell^\infty(\mathcal F):(\lambda_\Delta\mathbf 1_\Delta)_\Delta\in\mathcal I\big\},
$$
the scalar version of $\mathcal I$, consisting of the bounded functions on $\mathcal F$ that vanish along
the net $\Delta\nearrow\Gamma$, i.e.\ along the filter generated by the tails $\mathcal T_K$. Notice that $\mathcal I_{\mathbb C}$ strictly contains the space $c_0(\mathcal F)$ of functions vanishing at
infinity.\footnote{This can be seen by e.g. taking the indicator function of the singletons. Indeed, this function lies in $\mathcal I_{\mathbb C}$, as it
vanishes on every $\Delta$ containing a fixed two-point set, but not in $c_0(\mathcal F)$, as it equals $1$
on infinitely many $\Delta$.}

For $x\in\mathcal B_\Delta$ we also define
$$
\operatorname{dist}(x,\mathbb C\mathbf 1_\Delta):=\inf_{\mu\in\mathbb C}\|x-\mu\mathbf 1_\Delta\|_\Delta ,
$$
which is the distance of $x$ from the scalars (the infimum is attained). We now state our second result of this section.

\begin{theorem}\label{thm:center-quotient}
Let $\Gamma$ be countably infinite and $\mathcal B=M_\kappa(\mathbb C)$. Then
$$
Z([\mathcal C]^\infty)=q\big(Z(\mathcal C^\infty)\big),
$$
and $\lambda\mapsto q\big((\lambda_\Delta\mathbf 1_\Delta)_\Delta\big)$ induces an isometric $*$-isomorphism
$\ell^\infty(\mathcal F)/\mathcal I_{\mathbb C}\cong Z([\mathcal C]^\infty)$. 
Equivalently, for $a\in\mathcal C^\infty$, $q(a)$ is central
in $[\mathcal C]^\infty$ if and only if $$
\lim_{\Delta\nearrow\Gamma}\operatorname{dist}(a_\Delta,\mathbb C\mathbf 1_\Delta)=0.
$$
\end{theorem}
\noindent
To help the reader we briefly explain the strategy of the proof, starting with (\ref{ctr-lem:key})~Lemma below. First,
using a partial trace, an element $a\in\mathcal C^\infty$ is shown to act trivially, up to an error in $\mathcal I$,
on regions $K_\Delta\subseteq\Delta$ which grow to $\Gamma$. Second, the distance of $a_\Delta$ from the scalars is
controlled by its commutator with a rank-one partial isometry supported in $\Delta\setminus K_\Delta$. These
partial isometries form an element of $\mathcal C^\infty$, so centrality of $q(a)$ forces this commutator, and
hence the distance, to vanish asymptotically.

\begin{lemma}\label{ctr-lem:key}
Let $\Gamma$ be countably infinite, $\mathcal{B}=M_\kappa(\mathbb{C})$, and let $a=(a_\Delta)_\Delta\in\mathcal C^\infty$ be such that $q(a)\in Z([\mathcal C]^\infty)$. Then
$$
\lim_{\Delta\nearrow\Gamma}\operatorname{dist}(a_\Delta,\mathbb C\mathbf 1_\Delta)=0 .
$$
\end{lemma}

\begin{proof}
Since the center of $[\mathcal C]^\infty$ is $*$-closed and $\mathcal C^\infty$ is a $*$-algebra,
$\operatorname{Re}a=\frac12(a+a^*)$ and $\operatorname{Im}a=\frac1{2i}(a-a^*)$ are self-adjoint elements of $\mathcal C^\infty$
with central classes, and
$\operatorname{dist}(a_\Delta,\mathbb C\mathbf 1)\le\operatorname{dist}(\operatorname{Re}a_\Delta,\mathbb C\mathbf 1)+\operatorname{dist}(\operatorname{Im}a_\Delta,\mathbb C\mathbf 1)$, so we may assume $a=a^*$.

For $L\subseteq\Delta$ write $\mathcal B_\Delta=\mathcal B_L\otimes\mathcal B_{\Delta\setminus L}$, let
$(e_{ij})_{i,j=1}^m$ be the matrix units of $\mathcal B_L\cong M_m(\mathbb C)$, $m=\kappa^{|L|}$, and put
$$
E_L(x):=\frac1m\sum_{i,j}(e_{ij}\otimes\mathbf 1)\,x\,(e_{ji}\otimes\mathbf 1),\qquad x\in\mathcal B_\Delta .
$$
Writing $x=\sum_{k,l}e_{kl}\otimes x_{kl}$ and using $e_{ij}e_{kl}e_{ji}=\delta_{jk}\delta_{jl}e_{ii}$, we get
$$
E_L(x)=\mathbf 1\otimes\frac1m\sum_kx_{kk}\in\mathbf 1\otimes\mathcal B_{\Delta\setminus L},$$ 
and $E_L(x)^*=E_L(x^*)$.
Since $\sum_{i,j}e_{ij}e_{ji}=m\mathbf 1$, it follows that
$$
x-E_L(x)=\frac1m\sum_{i,j}(e_{ij}\otimes\mathbf 1)\big[e_{ji}\otimes\mathbf 1,x\big],
$$
and hence
\begin{equation}\label{eq:partial-trace}
\|x-E_L(x)\|\le \sum_{i,j}\big\|[x,e_{ij}\otimes\mathbf 1]\big\|.
\end{equation}
Since $a\in\mathcal C^\infty$ and $\iota_L(e_{ij})\in\mathcal B_{\rm loc}$, for every $L\in\mathcal F$ we have, along the net,
\begin{equation}\label{eq:first-id}
\sum_{i,j}\big\|[a_\Delta,\iota_L(e_{ij})_\Delta]\big\|\to0 .
\end{equation}
Fix finite sets $L_1\subseteq L_2\subseteq\cdots$ with $\bigcup_nL_n=\Gamma$, and $L_0:=\emptyset$. By
\eqref{eq:first-id} (with $L=L_n$ and $\varepsilon=\frac1n$) there are $F_n\in\mathcal F$ with
$$\sum_{i,j}\|[a_\Delta,\iota_{L_n}(e_{ij})_\Delta]\|<\frac1n
$$
for all $\Delta\supseteq F_n$. Replacing $F_n$ by $L_n\cup F_1\cup\dots\cup F_n$, we may assume $L_n\subseteq F_n\subseteq F_{n+1}$, and we
put $F_0:=\emptyset$. For
$\Delta\in\mathcal F$ let $n(\Delta):=\max\{n\ge0:F_n\subseteq\Delta\}$, which is finite since $L_n\subseteq F_n$, $\Delta$ is
finite and $\bigcup_nL_n=\Gamma$ is infinite, and set $K_\Delta:=L_{n(\Delta)}\subseteq\Delta$. If $\Delta\supseteq F_N$, then
$n(\Delta)\ge N$ and $K_\Delta\supseteq L_N$. In particular $n(\Delta)\to\infty$ along the net.

The above observations allow us to estimate the pertinent norm difference  in the following manner. 
We take $a'_\Delta:=E_{K_\Delta}(a_\Delta)=\mathbf 1\otimes y_\Delta$, where $y_\Delta=y_\Delta^*\in\mathcal B_{\Delta\setminus K_\Delta}$
since $a_\Delta$ is self-adjoint. By construction, $K_\Delta=L_{n(\Delta)}$ and $\Delta\supseteq F_{n(\Delta)}$,
\eqref{eq:partial-trace} and the choice of $F_n$ give
\begin{align}\label{distance 0}
\|a_\Delta-a'_\Delta\|\le\sum_{i,j}\big\|[a_\Delta,\iota_{K_\Delta}(e_{ij})_\Delta]\big\|<\frac1{n(\Delta)}, \qquad (n(\Delta)\geq 1),
\end{align}
and hence $\|a_\Delta-a'_\Delta\|\to0$ along the net, since $n(\Delta)\to\infty$.

The proof is concluded as follows. Let $\lambda_\pm$  be the largest and smallest eigenvalue of $y_\Delta$, with normalized eigenvectors
$v_\pm$, and put $w_\Delta:=|v_+\rangle\langle v_-|$ if $\lambda_+>\lambda_-$, and $w_\Delta:=0$ otherwise. A direct computation shows that
$\|w_\Delta\|\le1$ and 
$[y_\Delta,w_\Delta]=(\lambda_+-\lambda_-)w_\Delta$. This and the definition of the distance imply that
\begin{align}\label{distance 1}
\operatorname{dist}(y_\Delta,\mathbb C\mathbf 1)\le\big\|y_\Delta-\tfrac{\lambda_++\lambda_-}2\mathbf 1\big\|
=\tfrac12(\lambda_+-\lambda_-)=\tfrac12\|[y_\Delta,w_\Delta]\|.
\end{align}
Put $c_\Delta:=\mathbf 1\otimes w_\Delta$ and $c:=(c_\Delta)_\Delta$. Given $K\in\mathcal F$, choose $N$ with
$K\subseteq L_N$. If $\Delta\supseteq F_N$, then $K\subseteq L_N\subseteq K_\Delta$, so
$$
[c_\Delta,\iota_K(b)_\Delta]=0\qquad\text{for all }b\in\mathcal B_K\text{ and all }\Delta\supseteq F_N .
$$
By linearity, it follows that $c\in\mathcal C^\infty$, and $q(c)\in [\mathcal{C}]^\infty$.
Since $q(a)$ is central, $0=q([a,c])$, i.e., $[a,c]\in\mathcal I$.
\\\\
\noindent
Finally, since $\operatorname{dist}(a'_\Delta,\mathbb C\mathbf 1)=\operatorname{dist}(y_\Delta,\mathbb C\mathbf 1)$ and
$\|[a'_\Delta,c_\Delta]\|=\|[y_\Delta,w_\Delta]\|$, the previous computations \eqref{distance 0} and \eqref{distance 1} show that
$$
\operatorname{dist}(a_\Delta,\mathbb C\mathbf 1)\le\|a_\Delta-a'_\Delta\|+\tfrac12\|[a'_\Delta,c_\Delta]\|
\le2\|a_\Delta-a'_\Delta\|+\tfrac12\|[a_\Delta,c_\Delta]\|\ \longrightarrow\ 0,
$$
as must be.
\end{proof}

\noindent
We are now in a position to prove (\ref{thm:center-quotient})~Theorem.

\begin{proof}[Proof of (\ref{thm:center-quotient})~Theorem]
Recall from (\ref{lemma:center-scalars})~Proposition that $Z(\mathcal C^\infty)$ consists of the families
$(\lambda_\Delta\mathbf 1_\Delta)_\Delta$ with $\lambda\in\ell^\infty(\mathcal F)$.

The inclusion $q(Z(\mathcal C^\infty))\subseteq Z([\mathcal C]^\infty)$ follows by the homomorphism property and surjectivity of the map $q$.

To prove that $Z([\mathcal C]^\infty)\subseteq q(Z(\mathcal C^\infty))$,  let $z\in Z([\mathcal C]^\infty)$ and write $z=q(a)$ with
$a\in\mathcal C^\infty$. For each $\Delta\in\mathcal{F}$ choose $\lambda_\Delta\in\mathbb C$ with
$\|a_\Delta-\lambda_\Delta\mathbf 1_\Delta\|_\Delta=\operatorname{dist}(a_\Delta,\mathbb C\mathbf 1_\Delta)$. Taking $\mu=0$ in the
infimum gives $\|a_\Delta-\lambda_\Delta\mathbf 1_\Delta\|_\Delta\le\|a_\Delta\|_\Delta$, hence
$|\lambda_\Delta|\le\|a_\Delta\|_\Delta+\|a_\Delta-\lambda_\Delta\mathbf 1_\Delta\|_\Delta\le2\|a\|_\infty$. On account of (\ref{lemma:center-scalars})~Proposition, the family  defined by
$s:=(\lambda_\Delta\mathbf 1_\Delta)_\Delta$ lies in  $Z(\mathcal C^\infty)$. By construction and (\ref{ctr-lem:key})~Lemma,
$$\|a_\Delta-s_\Delta\|_\Delta=\operatorname{dist}(a_\Delta,\mathbb C\mathbf 1_\Delta)\to0,
$$ 
i.e.\ $a-s\in\mathcal I$. 
It follows that $z=q(a)=q(s)\in q(Z(\mathcal{C}^\infty))$. 

For the last statement, the direction $\implies)$ follows from (\ref{ctr-lem:key})~Lemma. Conversely, if $a\in\mathcal C^\infty$ satisfies
$\operatorname{dist}(a_\Delta,\mathbb C\mathbf 1_\Delta)\to0$, the same choice of $\lambda_\Delta$ gives
$a-s\in\mathcal I$, hence $q(a)=q(s)\in q(Z(\mathcal C^\infty))\subseteq Z([\mathcal C]^\infty)$.

We now show the desired isomorphism. For $\lambda\in\ell^\infty(\mathcal F)$ put
$s_\lambda:=(\lambda_\Delta\mathbf 1_\Delta)_\Delta$. The map $\theta\colon\ell^\infty(\mathcal F)\to[\mathcal C]^\infty$,
$\theta(\lambda):=q(s_\lambda)$, is a $*$-homomorphism, and (\ref{lemma:center-scalars})~Proposition and the previous computation imply that its range satisfies $\theta(\ell^\infty(\mathcal F))=q(Z(\mathcal C^\infty))=Z([\mathcal C]^\infty)$. The kernel is characterized by the equation $\theta(\lambda)=0$, which is equivalent to
$$q(s_\lambda)=0\iff s_\lambda\in\ker q=\mathcal I\iff\lim_{\Delta\nearrow\Gamma}\|\lambda_\Delta\mathbf 1_\Delta\|=0\iff\lim_{\Delta\nearrow\Gamma}|\lambda_\Delta|=0.
$$
As a result, $\ker\theta=\mathcal I_{\mathbb C}$ a closed ideal of $\ell^\infty(\mathcal F)$. 
Therefore,  $\theta$ induces an isometric
$*$-isomorphism $\ell^\infty(\mathcal F)/\mathcal I_{\mathbb C}\to[\mathcal C]^\infty$ onto $Z([\mathcal C]^\infty)$.
\end{proof}

\subsection{The algebra of $\gamma$-nets}
We now construct a $C^*$-subalgebra of
$[\mathcal{C}]^\infty$ containing all ``macroscopic averages'' (cf.\ \cite{Hepp,LMV,Raggio,DRW}).
These averages, called $\gamma$-nets (see (\ref{def:gamma-nets})~Definition below and see also \cite{DV2}), do not commute in general, but their classes do after passing to the quotient $[\mathcal B]_\sim$. Hence, the ensuing algebra is commutative and therefore resembles a classical observable algebra describing the macroscopic limit arising from the underlying quantum statistical mechanics.
\\\\
\noindent
The following definition generalizes the definition of $\gamma$-sequences on $\Gamma=\mathbb{Z}$ (see  \cite[Def. 2]{DV2})
to discrete additive subgroups $\Gamma\subset\mathbb{R}^d$, such as the lattices $\mathbb{Z}^d$.

\begin{definition}[$\gamma$-nets]\label{def:gamma-nets}
Let $\Gamma\subset\mathbb{R}^d$ be a discrete additive subgroup (e.g. $\mathbb{Z}^d$), and for $y\in\Gamma$, let $\gamma^y$ be
the translation automorphism of the quasi-local algebra, which maps
$\mathcal{B}_{\Lambda}$ onto $\mathcal{B}_{\Lambda+y}$. Fix a local observable
$A\in\mathcal{B}_{\Lambda_0}$ with $\Lambda_0\Subset\Gamma$, and set for $\Lambda\Subset\Gamma$ and $r\ge0$,
$$
r_0:=\max\{|x|:\ x\in\Lambda_0\}, \qquad
\Lambda^\circ_r:=\{y\in\Lambda:\ |y-x|>r\ \text{for all }x\in\Gamma\setminus\Lambda\}.
$$
Note that $\Lambda_0+y\subseteq\Lambda$ for every $y\in\Lambda^\circ_{r_0}$. The
associated \textbf{$\gamma$-net} is the family $a=(a_\Lambda)_{\Lambda\Subset\Gamma}$ given by
\begin{equation*}
a_\Lambda:=\frac{1}{|\Lambda|}\sum_{y\in\Lambda^\circ_{r_0}}
\iota_{\Lambda_0+y,\Lambda}\big(\gamma^y(A)\big)\in\mathcal{B}_\Lambda .
\end{equation*}
We denote by $[\mathcal{B}]^\infty_\gamma$ the $C^*$-subalgebra of $[\mathcal{B}]_\sim$
generated by the classes $q(a)$ of all $\gamma$-nets.
\hfill$\diamond$
\end{definition}
\noindent
(\ref{prop:gamma-nets})~Proposition below shows that $[\mathcal{B}]^\infty_\gamma$ is contained in $[\mathcal{C}]^\infty$.

\begin{proposition}\label{prop:gamma-nets}
Every $\gamma$-net belongs to $\mathcal{C}^\infty$. Moreover, the classes of
$\gamma$-nets commute pairwise in $[\mathcal{C}]^\infty$.
\end{proposition}

\begin{proof}
Let $a=(a_\Lambda)_{\Lambda\Subset\Gamma}$ be the $\gamma$-net generated by $A\in\mathcal{B}_{\Lambda_0}$, with $r_0$ as in
(\ref{def:gamma-nets})~Definition, i.e.
$$
a_\Lambda=\frac{1}{|\Lambda|}\sum_{y\in\Lambda^\circ_{r_0}}
\iota_{\Lambda_0+y,\Lambda}\big(\gamma^y(A)\big).
$$
We first show boundedness: since each $\gamma^y$ and each $\iota_{\Lambda_0+y,\Lambda}$ is
isometric,
$$
\|a_\Lambda\|\le\frac{1}{|\Lambda|}\sum_{y\in\Lambda^\circ_{r_0}}
\big\|\iota_{\Lambda_0+y,\Lambda}(\gamma^y(A))\big\|
=\frac{|\Lambda^\circ_{r_0}|}{|\Lambda|}\,\|A\|\le\|A\| .
$$
Hence $a=(a_\Lambda)_\Lambda$ is uniformly bounded.

Second, we prove the asymptotic commutation with local observables. To this end, let $K\Subset\Gamma$ and
$b\in\mathcal{B}_K$. If $\Lambda\not\supseteq K$, then $\iota_K(b)_\Lambda=0$, so we take
$\Lambda\supseteq K$, in which case $\iota_K(b)_\Lambda=b\otimes\mathbf{1}_{\Lambda\setminus K}$.
For $y\in\Lambda^\circ_{r_0}$, the element $\iota_{\Lambda_0+y,\Lambda}(\gamma^y(A))$ acts
nontrivially only on sites in $\Lambda_0+y$, so
$$
\big[\iota_{\Lambda_0+y,\Lambda}(\gamma^y(A)),\,\iota_K(b)_\Lambda\big]=0
\qquad\text{whenever }(\Lambda_0+y)\cap K=\varnothing.
$$
Let
$$
J_\Lambda:=\big\{y\in\Lambda^\circ_{r_0}:\ (\Lambda_0+y)\cap K\neq\varnothing\big\}.
$$
If $y\in J_\Lambda$, there are $x\in\Lambda_0$ and $w\in K$ with $x+y=w$, i.e.
$y=w-x$. Hence $J_\Lambda$ is contained in the image of the map
$(x,w)\mapsto w-x$ on $\Lambda_0\times K$, so $|J_\Lambda|\le|\Lambda_0||K|$, a bound
independent of $\Lambda$. Since the terms with $y\notin J_\Lambda$ vanish,
$$
[a_\Lambda,\iota_K(b)_\Lambda]=\frac{1}{|\Lambda|}\sum_{y\in J_\Lambda}
\big[\iota_{\Lambda_0+y,\Lambda}(\gamma^y(A)),\,\iota_K(b)_\Lambda\big],
$$
it therefore follows that
\begin{align*}
\big\|[a_\Lambda,\iota_K(b)_\Lambda]\big\|
\le\frac{2|\Lambda_0||K|}{|\Lambda|}\,\|A\|\,\|b\|.
\end{align*}
Since $\Gamma$ is infinite (see \S\ref{sec:full}), for every $N\in\mathbb{N}$
there is $K_N\Subset\Gamma$ with $|K_N|=N$, and every $\Lambda\supseteq K_N$ satisfies
$|\Lambda|\ge N$. Hence $|\Lambda|\to\infty$ along the net $\Lambda\nearrow\Gamma$, and therefore
$$
\lim_{\Lambda\nearrow\Gamma}\big\|[a_\Lambda,\iota_K(b)_\Lambda]\big\|=0.
$$
Since $K\Subset\Gamma$ and $b\in\mathcal{B}_K$ were arbitrary and $\mathcal B_{\rm loc}$ is the linear
span of the local families $\iota_K(b)$, this, together with the uniform boundedness shown
above, proves that $a\in\mathcal{C}^\infty$.

To prove the pairwise commutation, we let $a$ and $a'$ be the $\gamma$-nets generated by
$A\in\mathcal{B}_{\Lambda_0}$ (with radius $r_0$) and $A'\in\mathcal{B}_{\Lambda_1}$ (with
radius $r_1$), respectively. Then
$$
[a_\Lambda,a'_\Lambda]=\frac{1}{|\Lambda|^2}
\sum_{y\in\Lambda^\circ_{r_0}}\ \sum_{u\in\Lambda^\circ_{r_1}}
\Big[\iota_{\Lambda_0+y,\Lambda}\big(\gamma^y(A)\big),\,
\iota_{\Lambda_1+u,\Lambda}\big(\gamma^u(A')\big)\Big].
$$
The summand vanishes unless $(\Lambda_0+y)\cap(\Lambda_1+u)\neq\varnothing$, i.e.\
unless there are $x\in\Lambda_0$ and $x'\in\Lambda_1$ with $x+y=x'+u$, equivalently
$u=y+x-x'$. Thus, for each fixed $y$, at most $|\Lambda_0||\Lambda_1|$ values of $u$
give a nonzero term, and the number of nonzero terms is at most
$|\Lambda^\circ_{r_0}|\,|\Lambda_0||\Lambda_1|\le|\Lambda|\,|\Lambda_0||\Lambda_1|$. As a result,
$$
\big\|[a_\Lambda,a'_\Lambda]\big\|
\le\frac{1}{|\Lambda|^2}\cdot|\Lambda|\,|\Lambda_0||\Lambda_1|\cdot2\|A\|\|A'\|
=\frac{2|\Lambda_0||\Lambda_1|}{|\Lambda|}\,\|A\|\|A'\| ,
$$
which tends to $0$ as $\Lambda\nearrow\Gamma$. Hence
$[a,a']\in\mathcal{I}$, and since $q$ is a homomorphism,
$$
\big[q(a),q(a')\big]=q\big([a,a']\big)=0\qquad\text{in }[\mathcal{C}]^\infty.
$$
\end{proof}

\noindent
 Let $\mathcal{B}_{\gamma}\subset\prod_{\Lambda\Subset\Gamma}\mathcal{B}_\Lambda$ be the
$*$-algebra generated by all $\gamma$-nets. Its image $q(\mathcal{B}_{\gamma})$ is the
$*$-algebra generated by the classes of $\gamma$-nets, and $[\mathcal{B}]^\infty_\gamma$ is its
norm closure. We have the following.
\begin{corollary}\label{cor:Bgamma-commutative}
$[\mathcal{B}]^\infty_\gamma$ is a commutative $C^*$-subalgebra of $[\mathcal{C}]^\infty$.
\end{corollary}

\begin{proof}
Let $G:=\{q(a):\ a\text{ a }\gamma\text{-net}\}$, and let $C^*(G)$ denote the $C^*$-subalgebra
of $[\mathcal{B}]_\sim$ generated by $G$, so that $[\mathcal{B}]^\infty_\gamma=C^*(G)$.
By (\ref{prop:gamma-nets})~Proposition, $G\subseteq[\mathcal{C}]^\infty$, and
since $[\mathcal{C}]^\infty$ is a $C^*$-subalgebra of $[\mathcal{B}]_\sim$, $C^*(G)\subseteq[\mathcal{C}]^\infty$.

It is not difficult to see that $G$ is closed under the adjoint. If $a$ is the $\gamma$-net generated by
$A\in\mathcal{B}_{\Lambda_0}$, then, since each $\gamma^y$ and each
$\iota_{\Lambda_0+y,\Lambda}$ is a $*$-homomorphism,
$$
a_\Lambda^*=\frac{1}{|\Lambda|}\sum_{y\in\Lambda^\circ_{r_0}}
\iota_{\Lambda_0+y,\Lambda}\big(\gamma^y(A)\big)^*
=\frac{1}{|\Lambda|}\sum_{y\in\Lambda^\circ_{r_0}}
\iota_{\Lambda_0+y,\Lambda}\big(\gamma^y(A^*)\big),
$$
so $a^*$ is the $\gamma$-net generated by $A^*\in\mathcal{B}_{\Lambda_0}$. As $q$ is a
$*$-homomorphism, $q(a)^*=q(a^*)\in G$.

The fact that $C^*(G)$ is commutative follows from (\ref{prop:gamma-nets})~Proposition. Indeed, any two elements
of $G$ commute. Hence any two finite products of elements of $G$ commute, and by
bilinearity so do any two elements of their linear span. Since $G$ is
self-adjoint, this span is the $*$-algebra generated by $G$, which is dense in
$C^*(G)$. Since the closure of a commutative $*$-algebra is commutative, $C^*(G)=[\mathcal{B}]^\infty_\gamma$ is commutative.
\end{proof}

\noindent
The algebra $[\mathcal{B}]^\infty_\gamma$ enjoys further remarkable properties. Its
commutativity, established in (\ref{cor:Bgamma-commutative})~Corollary, holds for
every non-zero discrete additive subgroup $\Gamma\subset\mathbb{R}^d$. 
Other properties have so far only been proved for the $\gamma$-sequences of
\cite{DV2} on $\Gamma=\mathbb{Z}$, i.e.\ for averages along the intervals
$\Lambda_n=[-n,n]$, and for the commutative $C^*$-algebra generated by their
classes (which is a quotient of $[\mathcal{B}]^\infty_\gamma$, obtained by restricting
$\gamma$-nets to the intervals $\Lambda_n$):
\begin{itemize}
\item the $\gamma$-sequences constitute a continuous field of $C^*$-algebras over
$\mathbb{N}\cup\{\infty\}$, whose fiber at infinity is this commutative algebra
\cite[Prop.~6]{DV2};
\item each state $\omega$ on this algebra canonically induces a
translation-invariant state $\hat\omega$ on the quasi-local algebra, given on local
observables by $\hat\omega(A):=\omega([a_A])$, where $a_A$ is the $\gamma$-sequence
of $A$, and extended by continuity \cite[Rmk. 9]{Ven2026}. In this way, $\omega$ captures
the macroscopic averages of local observables and encodes the distribution over
the ergodic components of $\hat\omega$ \cite{Ven2026},  see \cite[Chapter~4]{Bratteli_Robinson_1981_I} for further details.
\end{itemize}

\section{$C^*$-algebraic construction of global observables in classical statistical mechanics}\label{sec:commutative}
In this section we focus on classical lattice systems, described by commutative quasi-local algebras (see e.g.\ \cite{Israel} for the quasi-local setting, both commutative and non-commutative), and construct the classical analogue of $\mathcal C^\infty$ by replacing commutators with Poisson brackets, as in \cite{Ven2026}.

Consider again the countably infinite set $\Gamma\subset\mathbb{R}^d$. To each $x\in\Gamma$ we
associate a unital commutative $C^*$-algebra $\mathcal{A}_x$ together with a dense unital
$*$-subalgebra $\dot{\mathcal{A}}_x\subset\mathcal{A}_x$ carrying a Poisson bracket
$\{\cdot,\cdot\}_x$ satisfying the Leibniz rule and $\{f,g\}_x^*=\{f^*,g^*\}_x$. This structure
plays an important role in equilibrium thermodynamics within classical statistical mechanics,
as it provides a natural framework for formulating the classical KMS condition \cite{DV1}.

For any finite subset $\Lambda\Subset\Gamma$, we denote the tensor product
$\bigotimes_{x\in\Lambda}\mathcal{A}_x$ by $\mathcal{A}_\Lambda$, equipped with the
supremum norm $\|\cdot\|_\Lambda$, and by $\dot{\mathcal{A}}_\Lambda\subset\mathcal{A}_\Lambda$
the algebraic tensor product of the $\dot{\mathcal{A}}_x$, $x\in\Lambda$, with the
Poisson bracket $\{f,g\}_\Lambda:=\sum_{x\in\Lambda}\{f,g\}_x$, where $\{\cdot,\cdot\}_x$
acts on the $x$-th tensor factor. For $\Lambda_0\Subset\Gamma$ and
$b\in\mathcal{A}_{\Lambda_0}$, let $\iota_{\Lambda_0}(b)$ be defined as in
Section \ref{sec:quasi local}, i.e.\ $\iota_{\Lambda_0}(b)_\Delta=b\otimes\mathbf{1}_{\Delta\setminus\Lambda_0}$
if $\Delta\supseteq\Lambda_0$ and $0$ otherwise, and let $\dot{\mathcal A}_{\rm loc}$ be the
$*$-algebra generated by the local families $\iota_{\Lambda_0}(b)$ with $\Lambda_0\Subset\Gamma$
and $b\in\dot{\mathcal A}_{\Lambda_0}$. As in the quantum case, it is their linear span. In
analogy with $\mathcal{C}^\infty$, we define
$$
\dot{\mathcal{D}}^\infty:=\Big\{(a_\Delta)_\Delta\in\prod_{\Delta\Subset\Gamma}\dot{\mathcal{A}}_\Delta:\
\lim_{\Delta\nearrow\Gamma}\big\|\{a_\Delta,b_\Delta\}_\Delta\big\|_\Delta=0
\ \text{ for all } b\in\dot{\mathcal A}_{\rm loc}\Big\},
$$
where $\prod_{\Delta\Subset\Gamma}\dot{\mathcal{A}}_\Delta$ denotes the set of bounded families,
i.e.\ $(a_\Delta)_\Delta$ with $a_\Delta\in\dot{\mathcal{A}}_\Delta$ and
$\sup_\Delta\|a_\Delta\|_\Delta<\infty$. By the Leibniz rule, boundedness, and compatibility of
the bracket with the involution, $\dot{\mathcal{D}}^\infty$ is a commutative $*$-subalgebra of
$\prod_{\Delta\Subset\Gamma}\mathcal{A}_\Delta$. For a finite region $\Lambda\Subset\Gamma$, we define
$$
\dot{\mathcal{D}}^\infty_\Lambda:=\Big\{(a_{\Delta})_{\Delta}\in\prod_{\Delta\Subset\Gamma}\dot{\mathcal{A}}_{\Delta}:\
\lim_{\Delta\nearrow\Gamma}\big\|\{a_{\Delta},\iota_\Lambda(b)_{\Delta}\}_{\Delta}\big\|_{\Delta}=0
\ \text{ for all } b\in\dot{\mathcal{A}}_\Lambda\Big\}.
$$
Since $\dot{\mathcal A}_{\rm loc}$ is the linear span of the local families and the bracket is
bilinear, we have, as for $\mathcal{C}^\infty$,
$$
\dot{\mathcal{D}}^\infty=\bigcap_{\Lambda\Subset\Gamma}\dot{\mathcal{D}}^\infty_\Lambda .
$$
Let $\mathcal{D}^\infty$ be the closure of $\dot{\mathcal{D}}^\infty$ in
$\prod_{\Delta\Subset\Gamma}\mathcal{A}_\Delta$ with respect to the norm
$\|\cdot\|_\infty:=\sup_{\Delta\Subset\Gamma}\|\cdot\|_\Delta$. It is a commutative
$C^*$-algebra. Let furthermore
$$
\mathcal{J}:=\Big\{(a_\Delta)_\Delta\in\prod_{\Delta\Subset\Gamma}\mathcal{A}_\Delta :
\lim_{\Delta\nearrow\Gamma}\|a_\Delta\|_\Delta=0\Big\}
$$
be the closed two-sided ideal defined as in the quantum case.
We claim that $\mathcal J\subset\mathcal D^\infty$, so that $\mathcal J$ is also a closed two-sided ideal of $\mathcal D^\infty$. To this avail, notice that for $j\in\mathcal J$ and $\varepsilon>0$, there is
$K\Subset\Gamma$ with $\|j_\Delta\|_\Delta<\varepsilon$ for all $\Delta\supseteq K$.
For $\Delta\not\supseteq K$ choose, by density of $\dot{\mathcal A}_\Delta$ in
$\mathcal A_\Delta$, an element $c_\Delta\in\dot{\mathcal A}_\Delta$ with
$\|j_\Delta-c_\Delta\|_\Delta<\varepsilon$, and define
$$
d_\Delta:=\begin{cases}0, & \Delta\supseteq K,\\ c_\Delta, & \Delta\not\supseteq K.\end{cases}
$$
Then $d:=(d_\Delta)_\Delta\in\dot{\mathcal{D}}^\infty$. Indeed, $d_\Delta\in\dot{\mathcal A}_\Delta$
for every $\Delta$, and $d$ is bounded. Moreover, for every $b\in\dot{\mathcal A}_{\rm loc}$ and every $\Delta\supseteq K$
we have $\{d_\Delta,b_\Delta\}_\Delta=\{0,b_\Delta\}_\Delta=0$, and hence
$\lim_{\Delta\nearrow\Gamma}\|\{d_\Delta,b_\Delta\}_\Delta\|_\Delta=0$.

To see that $d$ approximates $j$, we observe that for $\Delta\supseteq K$ it holds
$$\|j_\Delta-d_\Delta\|_\Delta=\|j_\Delta\|_\Delta<\varepsilon,$$ and for
$\Delta\not\supseteq K$ we have $\|j_\Delta-d_\Delta\|_\Delta=\|j_\Delta-c_\Delta\|_\Delta<\varepsilon$.
Hence
$$
\|j-d\|_\infty=\sup_{\Delta\Subset\Gamma}\|j_\Delta-d_\Delta\|_\Delta\le\varepsilon .
$$
As $\varepsilon>0$ was arbitrary, $j$ lies in the closure of $\dot{\mathcal{D}}^\infty$ with respect
to $\|\cdot\|_\infty$, i.e.\ $j\in \mathcal D^\infty$. 
\\\\
\noindent
Let then
$[\mathcal{A}]_\sim:=\prod_{\Delta\Subset\Gamma}\mathcal{A}_\Delta\big/\mathcal{J}$, with
quotient map $q$. The restriction $q|_{\mathcal D^\infty}$ is a $*$-homomorphism between between $C^*$-algebras so its range $q(\mathcal D^\infty)$ is closed and
$q(\mathcal D^\infty)= \mathcal D^\infty/\mathcal J$.
As a result, the pertinent quotient
$
[\mathcal{D}]^\infty:=q(\mathcal{D}^\infty)
$
is a $C^*$-subalgebra of $[\mathcal{A}]_\sim$ and
the classical analogue of $[\mathcal{C}]^\infty$.

\begin{remark}
Recall the tail $\sigma$-algebra from classical statistical mechanics: for configurations
$\omega=(\omega_x)_{x\in\Gamma}\in\Omega:=\prod_{x\in\Gamma}X$, where the measurable space $X$ is the
single-spin space and $\omega_x\in X$ denotes the ``spin at $x$'',
\begin{equation*}
\mathscr{T}_\infty := \bigcap_{\Lambda \Subset \Gamma} \mathscr{F}_{\Lambda^c},
\qquad  \mathscr{F}_{\Lambda^c}:=\sigma\big(\pi_{\Gamma\setminus\Lambda}\big),
\end{equation*}
where $\pi_{\Gamma\setminus\Lambda}\colon\Omega\to X^{\Gamma\setminus\Lambda}$,
$\omega\mapsto(\omega_x)_{x\in\Gamma\setminus\Lambda}$, is the canonical projection and
$X^{\Gamma\setminus\Lambda}$ carries the product $\sigma$-algebra (cf.\ Appendix \ref{App 1}),
so that $\mathscr{F}_{\Lambda^c}$ is the $\sigma$-algebra of events that only depend on the spins
located outside $\Lambda$. The algebra $\mathcal{D}^\infty$ may be viewed as a $C^*$-algebraic analogue of $\mathscr{T}_\infty$, with insensitivity to finitely many
spins replaced by asymptotic vanishing of Poisson brackets with local observables.
\hfill$\diamond$
\end{remark}
\noindent
We have the following result, connecting $[\mathcal{D}]^\infty$ with tail-measurable functions.

\begin{proposition}\label{proposition 12}
Let $X$ be a connected, second countable, finite-dimensional symplectic
manifold. For every $x\in\Gamma$ let $\mathcal{A}_x:=C_0(X)+\mathbb{C}\mathbf{1}$ be the
unitization of $C_0(X)$, with dense Poisson $*$-subalgebra
$\dot{\mathcal{A}}_x:=C_c^\infty(X)+\mathbb{C}\mathbf{1}$ equipped with the symplectic Poisson
bracket. Let $\Omega:=\prod_{x\in\Gamma}X$ with the product topology, and let
$\mathscr{T}_\infty$ be the tail $\sigma$-algebra. For a self-adjoint $a=(a_\Lambda)_\Lambda\in\mathcal{D}^\infty$
define
$$
f_a(\omega):=\limsup_{\Lambda\nearrow\Gamma}a_\Lambda(\omega_\Lambda),\qquad\omega\in\Omega,
$$
where $\omega_\Lambda:=\omega|_\Lambda$, and for general $a\in\mathcal{D}^\infty$ set
$f_a:=f_{\mathrm{Re}\,a}+i f_{\mathrm{Im}\,a}$. Then $f_a$ depends only on the class
$q(a)\in[\mathcal{D}]^\infty$, it is bounded, and it is $\mathscr{T}_\infty$-measurable.
\end{proposition}

\begin{proof}[Proof of (\ref{proposition 12})~Proposition]
Each $\mathcal{A}_\Lambda$ is a $C^*$-algebra of bounded continuous functions on the $|\Lambda|$-fold cartesian product of $X$  with itself, 
$X^\Lambda:=\prod_{x\in\Lambda}X$, and $\|\cdot\|_\Lambda$ is the supremum norm over $X^\Lambda$. We identify
$a_\Lambda\in\mathcal{A}_\Lambda$ with the function 
$\omega\mapsto a_\Lambda(\omega_\Lambda)$ on
$\Omega$. Since $f_a=f_{\mathrm{Re}\,a}+i f_{\mathrm{Im}\,a}$, where
$\mathrm{Re}\,a=\tfrac12(a+a^*)$ and $\mathrm{Im}\,a=\tfrac1{2i}(a-a^*)$ are self-adjoint
elements of $\mathcal{D}^\infty$ with $q(\mathrm{Re}\,a)=\mathrm{Re}\,q(a)$ and
$q(\mathrm{Im}\,a)=\mathrm{Im}\,q(a)$, it suffices to prove the claims for
self-adjoint, i.e.\ real-valued, $a\in\mathcal{D}^\infty$.

We first claim that $f_a$ is well-defined and bounded. For bounded real nets
$(x_\Lambda)_\Lambda$, $(y_\Lambda)_\Lambda$,
\begin{align}\label{ineq: limsup}
\Big|\limsup_{\Lambda\nearrow\Gamma}x_\Lambda-\limsup_{\Lambda\nearrow\Gamma}y_\Lambda\Big|
\le\limsup_{\Lambda\nearrow\Gamma}|x_\Lambda-y_\Lambda| .
\end{align}
Applied pointwise, this gives, for self-adjoint $a,b\in\mathcal{D}^\infty$,
\begin{equation}\label{eq:f-lipschitz}
\|f_a-f_b\|_\infty\le\limsup_{\Lambda\nearrow\Gamma}\|a_\Lambda-b_\Lambda\|_\Lambda.
\end{equation}
If $q(a)=q(b)$, then $a-b\in\mathcal{J}$, so the right-hand side of \eqref{eq:f-lipschitz}
vanishes and $f_a=f_b$. Thus $f_a$ depends only on the class $q(a)$. Moreover, taking $b=0$
in \eqref{eq:f-lipschitz} we get
$$
\|f_a\|_\infty\le\limsup_{\Lambda\nearrow\Gamma}\|a_\Lambda\|_\Lambda=\|q(a)\|_{[\mathcal{A}]_\sim},
$$
completing the proof of the claim.

Second, we show that $f_a$ is tail measurable. Since $\Gamma$ is countable, so is $\mathcal F$, and
$$
f_a=\inf_{K\in\mathcal{F}}\ \sup_{\Lambda\supseteq K}\ a_\Lambda\circ\pi_\Lambda
$$
is a countable infimum of countable suprema of continuous functions on $\Omega$, hence Borel
measurable. As $X$ is second countable, the Borel $\sigma$-algebra of $\Omega$ is the product
$\sigma$-algebra $\Sigma_\Gamma$, so by (\ref{lemma: tail final})~Proposition it suffices to show that $f_a$
depends only on coordinates outside every finite region.
Our strategy is to prove this first for self-adjoint $\dot a\in\dot{\mathcal D}^\infty$, the general case will follow by an
approximation argument. To this avail, we begin by showing that $f_{\dot a}$ is invariant under Hamiltonian
flows acting at a single site.

Let hereto
$a=\dot a\in\dot{\mathcal{D}}^\infty$ be self-adjoint. Fix $x\in\Gamma$ and a real-valued function
$g\in C_c^\infty(X)$, and let $\varphi^g_t$ be the Hamiltonian flow of $g$ on $X$,
which is complete since $g$ has compact support.
For $t\in\mathbb R$ let $\Phi_t^x(\omega)\in\Omega$ be defined by
$$
\Phi_t^{x}(\omega)_y:=
\begin{cases}
\varphi^g_t(\omega_x), & y=x,\\
\omega_y, & y\neq x,
\end{cases}
\qquad y\in\Gamma .
$$
For $\Lambda\ni x$, the chain rule gives 
$$
\dot a_\Lambda\big(\Phi_t^x(\omega)_\Lambda\big)-\dot a_\Lambda(\omega_\Lambda)
=\int_0^t\big\{\dot a_\Lambda,\iota_{\{x\}}(g)_\Lambda\big\}_\Lambda\big(\Phi_s^x(\omega)_\Lambda\big)\,ds ,
$$
which follows from integrating the identity
$\frac{d}{dt}(h\circ\varphi^g_t)=\{h,g\}\circ\varphi^g_t$.
Hence
$$
\big|\dot a_\Lambda\big(\Phi_t^x(\omega)_\Lambda\big)-\dot a_\Lambda(\omega_\Lambda)\big|
\le|t|\,\big\|\{\dot a_\Lambda,\iota_{\{x\}}(g)_\Lambda\}_\Lambda\big\|_\Lambda .
$$
Since $\dot a\in\dot{\mathcal{D}}^\infty$ and $g\in\dot{\mathcal{A}}_{\{x\}}$, the right-hand
side tends to $0$ as $\Lambda\nearrow\Gamma$. Hence, inequality \eqref{ineq: limsup} implies that
$f_{\dot a}(\Phi_t^x(\omega))=f_{\dot a}(\omega)$ for all $t\in\mathbb{R}$ and $\omega\in\Omega$.

Subsequently, we show that $f_{\dot a}$ is insensitive to changes of finitely many
coordinates, i.e. that $f_{\dot a}$ depends only on coordinates outside every finite region. Let $\omega,\rho\in\Omega$ differ only at a single site $x\in\Gamma$.
Since $X$ is connected and symplectic, the group generated by the flows of time-independent
Hamiltonians in $C_c^\infty(X)$ acts transitively on $X$. Hence
there are real $g_1,\dots,g_n\in C_c^\infty(X)$ and $t_1,\dots,t_n\in\mathbb{R}$ such
that 
$$
\varphi^{g_n}_{t_n}\circ\cdots\circ\varphi^{g_1}_{t_1}(\omega_x)=\rho_x.
$$ Applying the
invariance just proved to each of these flows at the site $x$, we obtain
$f_{\dot a}(\rho)=f_{\dot a}(\omega)$. By induction on the number of sites,
$$
\forall\,\Lambda_0\Subset\Gamma,\ \forall\,\omega,\rho\in\Omega:\quad
\omega|_{\Gamma\setminus\Lambda_0}=\rho|_{\Gamma\setminus\Lambda_0}\implies f_{\dot a}(\omega)=f_{\dot a}(\rho).
$$
By (\ref{lemma: tail final})~Proposition $f_{\dot a}$ is tail-measurable.

Finally, let $a\in\mathcal{D}^\infty$ be self-adjoint. Since $\mathcal{D}^\infty$ is the
norm closure of the $*$-algebra $\dot{\mathcal{D}}^\infty$, there are self-adjoint
$\dot a^{(n)}\in\dot{\mathcal{D}}^\infty$ with $\|a-\dot a^{(n)}\|_\infty<1/n$  (which follows by e.g. taking the real parts of the approximants). By \eqref{eq:f-lipschitz},
$\|f_a-f_{\dot a^{(n)}}\|_\infty<1/n$, so $f_a$ is a uniform limit of
$\mathscr{T}_\infty$-measurable functions and therefore itself
$\mathscr{T}_\infty$-measurable. This concludes the proof.
\end{proof}
\noindent
\begin{remark}
We would like to point out to the reader that the map $q(a)\mapsto f_a$ is not linear: for the
scalar family $a_\Lambda:=(-1)^{|\Lambda|}\mathbf{1}\in\dot{\mathcal{A}}_\Lambda$ we have
$a\in\dot{\mathcal{D}}^\infty$ and $f_a=f_{-a}=1$, whereas $f_{a+(-a)}=0$. As a result, it cannot
be used to transfer the algebraic structure of $[\mathcal{D}]^\infty$ to an algebra of functions
on $\Omega$. Moreover, we do not know whether every bounded tail-measurable function on $\Omega$
is of the form $f_a$ for some $a\in\mathcal{D}^\infty$.
\hfill$\diamond$
\end{remark}

\appendix
\section{Measurability and tail measurability}\label{App 1}
Let $(X_1,\Sigma_1)$ and $(X_2,\Sigma_2)$ be measurable spaces with $X_2\neq\emptyset$,
and let $Y$ be a Hausdorff topological space with Borel $\sigma$-algebra
$\text{Bor}(Y)$. Recall that a map $f\colon(Z_1,\mathcal{S}_1)\to(Z_2,\mathcal{S}_2)$
between measurable spaces is $(\mathcal{S}_1,\mathcal{S}_2)$-measurable if
$f^{-1}(B)\in\mathcal{S}_1$ for all $B\in\mathcal{S}_2$. For a $\sigma$-algebra
$\mathcal{S}$ on a set $Z$ and a map $f\colon Z\to Y$, we simply say that $f$ is
$\mathcal{S}$-measurable if it is $(\mathcal{S},\text{Bor}(Y))$-measurable.

Let $\pi_1\colon X_1\times X_2\to X_1$, $(x_1,x_2)\mapsto x_1$, be the canonical
projection, and let
$$
\sigma(\pi_1):=\{\pi_1^{-1}(A) : A\in\Sigma_1\}=\{A\times X_2 : A\in\Sigma_1\}
$$
be the smallest $\sigma$-algebra on $X_1\times X_2$ for which $\pi_1$ is
$(\cdot,\Sigma_1)$-measurable.

\begin{lemma}\label{lem:factorization}
A map $f\colon X_1\times X_2\to Y$ is $\sigma(\pi_1)$-measurable if and only if there
exists a $\Sigma_1$-measurable map $g\colon X_1\to Y$ such that $f=g\circ\pi_1$.
\end{lemma}
\begin{proof}
\textbf{($\Leftarrow$)} Let $B\in\text{Bor}(Y)$. Then
$f^{-1}(B)=\pi_1^{-1}\big(g^{-1}(B)\big)$, and $g^{-1}(B)\in\Sigma_1$, hence
$f^{-1}(B)\in\sigma(\pi_1)$.

\textbf{($\Rightarrow$)} We first show that $f(x_1,x_2)=f(x_1,x_2')$ for all $x_1\in X_1$ and
$x_2,x_2'\in X_2$. Since $Y$ is Hausdorff, the singleton
$C:=\{f(x_1,x_2)\}$ is closed, hence Borel, so $f^{-1}(C)=A\times X_2$ for some
$A\in\Sigma_1$. As $(x_1,x_2)\in f^{-1}(C)$, we have $x_1\in A$, hence
$(x_1,x_2')\in A\times X_2=f^{-1}(C)$, i.e.\ $f(x_1,x_2')=f(x_1,x_2)$.

Now fix $x_2^0\in X_2$ and define $g\colon X_1\to Y$, $g(x_1):=f(x_1,x_2^0)$. By the
above, $g\circ\pi_1=f$. To show that $g$ is $\Sigma_1$-measurable, let
$C\in\text{Bor}(Y)$ and write $f^{-1}(C)=A_C\times X_2$ with $A_C\in\Sigma_1$. Then
$$
x_1\in g^{-1}(C)\iff (x_1,x_2^0)\in f^{-1}(C)=A_C\times X_2\iff x_1\in A_C,
$$
so $g^{-1}(C)=A_C\in\Sigma_1$.
\end{proof}

\noindent
For each $x\in\Gamma$ let $(X_x,\Sigma_x)$ be a measurable space with $X_x\neq\emptyset$.
For $\Lambda\subseteq\Gamma$ let $X^\Lambda:=\prod_{x\in\Lambda}X_x$, equipped with the
product $\sigma$-algebra $\Sigma_\Lambda$, and set $\Omega:=X^\Gamma$. Let
$\pi_\Lambda\colon\Omega\to X^\Lambda$ denote the canonical projection, and write
$\omega_\Lambda:=\pi_\Lambda(\omega)$ for $\omega\in\Omega$. For $\Lambda\subseteq\Gamma$ we
identify $\Omega\cong X^{\Gamma\setminus\Lambda}\times X^{\Lambda}$; under this
identification $\Sigma_\Gamma=\Sigma_{\Gamma\setminus\Lambda}\otimes\Sigma_\Lambda$ and
$$
\sigma(\pi_{\Gamma\setminus\Lambda}):=\{\pi_{\Gamma\setminus\Lambda}^{-1}(A) : A\in\Sigma_{\Gamma\setminus\Lambda}\}
=\{A\times X^{\Lambda} : A\in\Sigma_{\Gamma\setminus\Lambda}\}.
$$
The \textbf{tail $\sigma$-algebra} is
$$
\mathscr{T}_\infty:=\bigcap_{\Lambda\Subset\Gamma}\sigma(\pi_{\Gamma\setminus\Lambda}),
$$
and a map $f\colon\Omega\to Y$ is called \textbf{tail-measurable} if it is $\mathscr{T}_\infty$-measurable.

\begin{lemma}\label{prop:tail-factorization}
A map $f\colon\Omega\to Y$ is tail-measurable if and only if for every finite
$\Lambda\subset\Gamma$ there exists a $\Sigma_{\Gamma\setminus\Lambda}$-measurable map
$g_\Lambda\colon X^{\Gamma\setminus\Lambda}\to Y$ such that
$f=g_\Lambda\circ\pi_{\Gamma\setminus\Lambda}$.
\end{lemma}
\begin{proof}
By definition of $\mathscr{T}_\infty$, $f$ is tail-measurable if and only if
$f^{-1}(B)\in\sigma(\pi_{\Gamma\setminus\Lambda})$ for every $B\in\text{Bor}(Y)$ and every
finite $\Lambda\subset\Gamma$, i.e.\ if and only if $f$ is
$\sigma(\pi_{\Gamma\setminus\Lambda})$-measurable for every finite $\Lambda\subset\Gamma$.
The claim follows by applying (\ref{lem:factorization})~Lemma with
$X_1=X^{\Gamma\setminus\Lambda}$ and $X_2=X^\Lambda$.
\end{proof}

\begin{proposition}\label{lemma: tail final}
Let $f\colon\Omega\to Y$ be $\Sigma_\Gamma$-measurable. Then $f$ is tail-measurable if
and only if for every finite $\Lambda_0\subset\Gamma$ we have $f(\omega)=f(\rho)$ for
all $\omega,\rho\in\Omega$ with $\omega_{\Gamma\setminus\Lambda_0}=\rho_{\Gamma\setminus\Lambda_0}$.
\end{proposition}
\begin{proof}
\textbf{($\Rightarrow$)} By (\ref{prop:tail-factorization})~Lemma,
$f=g_{\Lambda_0}\circ\pi_{\Gamma\setminus\Lambda_0}$, hence
$f(\omega)=g_{\Lambda_0}(\omega_{\Gamma\setminus\Lambda_0})
=g_{\Lambda_0}(\rho_{\Gamma\setminus\Lambda_0})=f(\rho)$.

\textbf{($\Leftarrow$)} Fix a finite $\Lambda_0\subset\Gamma$ and $\eta\in X^{\Lambda_0}$, and
define $g\colon X^{\Gamma\setminus\Lambda_0}\to Y$ by $g(\zeta):=(f\circ s)(\zeta)$,  where $s(\zeta)=(\zeta,\eta)$ under the identification
$\Omega\cong X^{\Gamma\setminus\Lambda_0}\times X^{\Lambda_0}$.
 Since $s:X^{\Gamma\setminus \Lambda_0}\to \Omega$ is measurable, and $f$ is measurable by hypothesis, $g$ is
$\Sigma_{\Gamma\setminus\Lambda_0}$-measurable. By assumption,
$f(\omega)=f(\omega_{\Gamma\setminus\Lambda_0},\eta)=g(\omega_{\Gamma\setminus\Lambda_0})$
for all $\omega\in\Omega$, i.e.\ $f=g\circ\pi_{\Gamma\setminus\Lambda_0}$. Since
$\Lambda_0$ was arbitrary, $f$ is tail-measurable by
(\ref{prop:tail-factorization})~Lemma.
\end{proof}

\clearpage\phantomsection

\end{document}